\documentclass[sigconf,nonacm]{acmart}
\setcopyright{none}
\usepackage{adjustbox}
\usepackage{xurl}
\AtBeginDocument{\hypersetup{hidelinks}}
\usepackage{amsmath}
\usepackage{booktabs}
\usepackage{float}
\usepackage{enumitem}
\usepackage{flafter}
\usepackage{array}
\usepackage{listings}
\usepackage{needspace}
\usepackage{tabularx}

\usepackage{tcolorbox}
\tcbuselibrary{skins,breakable,listings}

\newtcblisting{promptbox}[1]{
  enhanced,
  breakable,
  listing only,
  title={#1},
  title after break={#1 (continued)},
  fonttitle=\bfseries\small,
  coltitle=black,
  colback=white,
  colbacktitle=black!5,
  colframe=black!40,
  boxrule=0.4pt,
  arc=1mm,
  left=2mm,
  right=2mm,
  top=2mm,
  bottom=2mm,
  before skip=8pt,
  after skip=8pt,
  listing options={
    style=foodbodyprompt,
    frame=none
  }
}

\lstdefinestyle{foodbodyprompt}{
  basicstyle=\normalfont\ttfamily\scriptsize,
  breaklines=true,
  breakatwhitespace=false,
  columns=fullflexible,
  keepspaces=true,
  showstringspaces=false,
  frame=single,
  framesep=2mm
}
\lstnewenvironment{Prompt}{\lstset{style=foodbodyprompt}}{}

\begin{document}

\title[FoodBody Agents for Human Self-Prediction]{FoodBody: Exploring Multidimensional Human Self-Prediction with Personalized AI Agents in Everyday Eating Decisions}

\author{Minsol Michelle Kim}
\authornote{Corresponding author: \href{mailto:minsol@mit.edu}{minsol@mit.edu}.}
\affiliation{
  \department{MIT Media Lab}
  \institution{Massachusetts Institute of Technology}
  \city{Cambridge}
  \state{MA}
  \country{United States}}
  
\author{Chelsea E. Boccagno}
\affiliation{
  \department{Department of Psychiatry}
  \institution{Massachusetts General Hospital}
  \city{Boston}
  \state{MA}
  \country{United States}}

\author{Navya Tiwari}
\affiliation{
  \institution{Olin College of Engineering}
  \city{Needham}
  \state{MA}
  \country{United States}}

\author{Chenyu Zhang}
\affiliation{
  \institution{Harvard University}
  \city{Cambridge}
  \state{MA}
  \country{United States}}

\author{Paul Pu Liang}
\affiliation{
  \department{MIT Media Lab}
  \institution{Massachusetts Institute of Technology}
  \city{Cambridge}
  \state{MA}
  \country{United States}}

\renewcommand{\shortauthors}{Kim et al.}

\begin{abstract}
\textcolor{black}{Beyond improving AI's ability to predict users, can we help people better anticipate the outcomes of their own choices? We explore} \emph{human self-prediction} \textcolor{black}{as an explicit design and evaluation target} for personalized AI. We present \textbf{FoodBody}, a mobile app supporting repeated prediction--experience--reflection practice, with agents drawing on personal histories to resurface experiences (Retrospective) or suggest \textcolor{black}{forecast-informed alternatives} (Prospective) \textcolor{black}{at subsequent meal decisions}. In a three-week mixed-methods field study ($N=34$; 1,011 logged meals), participants were randomly assigned to predict either \textcolor{black}{multidimensional} Body outcomes or Decision satisfaction, with \textcolor{black}{on-demand} AI support during Week~2. Self-prediction accuracy improved significantly within both conditions during and after AI support relative to baseline; experienced decision satisfaction increased more under Decision focus; and self-reported Body--Food Choice Congruence increased from pre- to post-study. Despite higher Prospective support ratings, \textcolor{black}{interviews revealed distinct uses for both orientations, informing when and how personal agents can support human self-prediction in everyday decisions.}
\end{abstract}



\begin{teaserfigure}
  \centering
  \includegraphics[width=\linewidth]{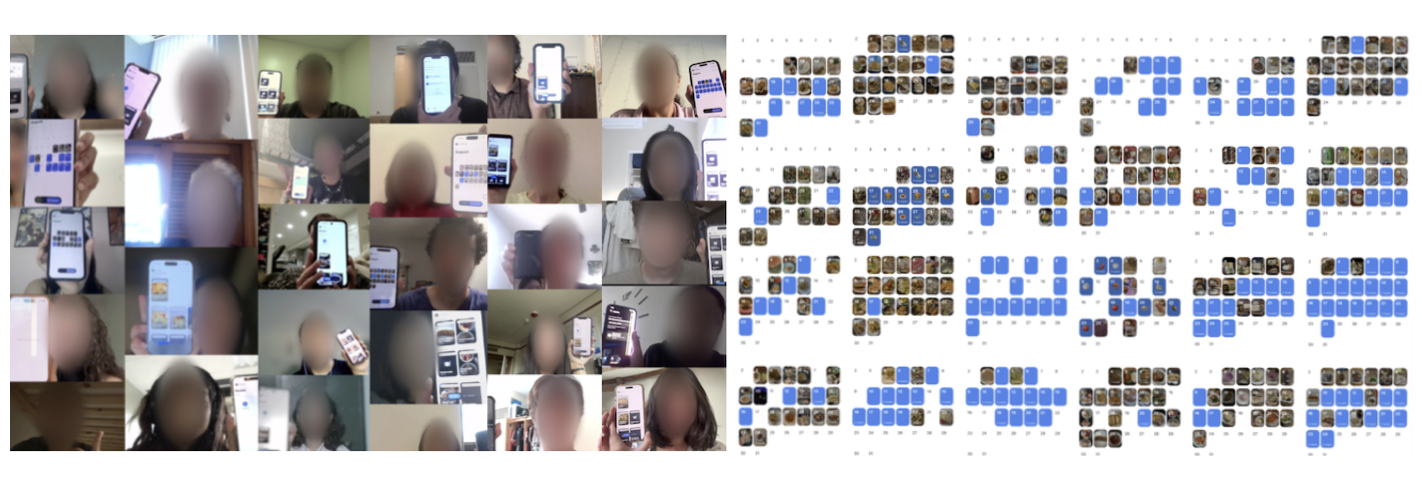}
  \vspace{-5pt}
    \caption{\textit{Can personalized AI agents support human self-prediction in everyday meal decisions?}
In a three-week field study with FoodBody ($N=34$, \textit{left}), participants predicted either five bodily and affective outcomes (\emph{Body}, $n=16$) or meal choice satisfaction (\emph{Decision}, $n=18$) before eating. Afterward, all participants reported all six outcomes and reflected on discrepancies between predictions and experiences. Each meal contributed to a personal history shared by participants and FoodBody agents (\textit{right}). During the AI-supported week, participants could ask FoodBody agents to retrieve relevant past experiences (\texttt{LookBack}) or suggest alternatives and forecast their outcomes (\texttt{LookForward}), quoting supporting evidence from participants' meal histories.}
  \label{fig:overall-system}
\end{teaserfigure}
\maketitle
\section{Introduction}

\textcolor{black}{AI agents increasingly draw on user histories to provide personalized support, yet anticipating subjective, context-dependent, and evolving human outcomes remains challenging. In everyday decision-making, people face a similar predictive challenge: anticipating outcomes before they can be experienced.} Beyond making AI better at user modeling, we ask: \textit{can the same personal histories and AI help people develop their own capacity for self-prediction}---the ability to anticipate the outcomes of their own choices? Developing this capacity is nontrivial; people tend to remember earlier predictions as more accurate than they actually were, making it harder to recognize and adjust inaccurate expectations~\cite{MeyvisRatnerLevav2010}. How can we support people in connecting what they \textit{expected} with what they later \textit{experienced}?

Everyday meal choices provide a rich setting for studying human self-prediction and exploring new objectives for AI support, as they offer frequent occasions to \textcolor{black}{self-experiment (\S\ref{sec:RelatedWork-Multidimensional})} for people to learn from subjective, multidimensional, and context-dependent experiences. \textcolor{black}{\textit{Consider someone who buys a chicken Caesar wrap from the closest cafe during a short lunch break before a meeting, expecting a quick, filling meal. They become hungry again during the meeting.} Focusing on their bodily response might lead them to reconsider how filling a wrap would be for lunch, whereas focusing on their decision could lead them to wonder if they should meal prep from home. This example illustrates two related but distinct targets of self-prediction: \textbf{Body} outcomes, concerning one's experienced bodily responses, and \textbf{Decision} satisfaction, concerning one's evaluation of the choice itself (\S\ref{sec:RelatedWork-Multidimensional}).} 
As preferences and circumstances evolve, people may struggle to recall and apply relevant insights from past experiences at subsequent decision points. \textcolor{black}{How personalized AI might support this human challenge across different \emph{outcomes} is less understood.} 

\textcolor{black}{To investigate human self-prediction as an explicit design and evaluation target for personalized AI,} we developed \textbf{FoodBody}, a mobile app designed to support people's own informed decisions \textcolor{black}{rather than select optimal meals on their behalf.} FoodBody supports repeated \emph{prediction--experience--reflection} practice (\S\ref{sec:prediction-loop}), enabling users to examine their expectations against actual outcomes while building personal meal histories. During meal decisions, users can request two forms of personalized AI support: \textbf{\textsc{LookBack}} provides \emph{retrospective} support by resurfacing relevant past experiences and reflections, while \textbf{\textsc{LookForward}} provides \emph{prospective} support by suggesting alternatives and forecasting their outcomes based on personal meal history and current context. \textcolor{black}{We made both orientations available on demand to examine when and how people seek and perceive each form of support.}

We evaluated FoodBody in a three-week mixed-methods field study (N = 34; 1,011 logged meals). Participants were randomly assigned to one of two \emph{Outcome Focus} conditions, \textit{predicting} either five \emph{Body} outcomes or \emph{Decision} satisfaction, and reporting all six \textit{experienced} outcomes. All participants followed the same \textit{prediction--experience--reflection} workflow across Baseline, AI-Supported, and a Post-AI week. This study investigates three research questions: 

\begin{itemize}
    \item \textbf{RQ1 --- Self-Prediction and Experienced Outcomes.}
    How does \textit{self-prediction accuracy} (\S\ref{sec:measures}) change within each \emph{Outcome Focus} (Body vs. Decision), and do changes in \textit{experienced outcomes} differ between conditions?

    \item \textbf{RQ2 --- Broader Self-Regulatory Change.} How do eating self-regulation, Body--Food Choice Congruence, and Body Awareness change over the study (\S\ref{sec:measures-RQ2}), and do changes differ between \emph{Outcome Focus} conditions?
    
    \item \textbf{RQ3 --- \textcolor{black}{Exploring} AI Support Mechanisms.} How do participants use and perceive \textit{retrospective} and \textit{prospective} AI support for everyday meal decision-making?
\end{itemize}

\textit{Self-prediction accuracy (\S\ref{sec:measures-RQ1})} was significantly higher in Weeks~2 and~3 than at baseline within each \emph{Outcome Focus} condition. \textit{Experienced} decision satisfaction increased more in the Decision condition, whereas changes in \textit{experienced} Body outcomes did not differ significantly between conditions (RQ1). Body--Food Choice Congruence increased from pre- to post-study, while eating self-regulation increased significantly during Week~2 but not across the full study. Neither body awareness nor between-condition differences in self-regulatory change reached significance (RQ2). \textit{Prospective} support received significantly higher \textit{relevance, usefulness,} and \textit{influence} ratings than \textit{Retrospective} support, while interviews revealed complementary uses for both (RQ3). We make three contributions:

\begin{enumerate}
    \item \textcolor{black}{The \textbf{FoodBody system}, supporting repeated \textit{prediction--experience--reflection} practice alongside \textit{retrospective} and \textit{prospective} AI support grounded in personal histories, positioning \textbf{human self-prediction} as an explicit design and evaluation target for  AI while preserving human agency.}
    \item \textcolor{black}{\textbf{Empirical findings} from a three-week mixed-methods field study ($N=34$; 1,011 logged meals), characterizing longitudinal changes in self-prediction accuracy, experienced outcomes, and broader self-regulatory measures across two randomized \emph{Outcome Focus} conditions.}

    \item \textcolor{black}{\textbf{Human-Agent Interaction design insights} into when and how personal AI can make accumulated histories useful to people in everyday decisions, grounded in interaction logs, self-report measures, and interviews.}
\end{enumerate}
\vspace{-5pt}
\section{Related Work}
\label{sec:related-work}
\label{sec:related-work}
What should personalized AI enable people to learn from their accumulated histories? We approach this question through three strands of research: learning from self-prediction errors (\S\ref{sec:RelatedWork-SelfPrediction}), multidimensional eating experiences and self-experimentation (\S\ref{sec:RelatedWork-Multidimensional}), and personalized AI for human reasoning and learning (\S\ref{sec:RelatedWork-HumanDevelopment}).
\vspace{-5pt}
\subsection{Learning from Self-Prediction}
\label{sec:RelatedWork-SelfPrediction}

\textit{Self-prediction} in behavioral science concerns people's attempts to predict their future behaviors, which can be biased by overweighting current intentions and underestimating situational barriers~\cite{PoonKoehlerBuehler2014SelfPrediction}. Related research on \emph{affective forecasting} examines how people anticipate their future emotional responses~\cite{WilsonGilbert2005AffectiveForecasting}. Learning from inaccurate predictions can be challenging, as people may retrospectively distort their original expectations, whereas reminders of those expectations can facilitate learning~\cite{MeyvisRatnerLevav2010}. HCI research has explored ways to make prediction discrepancies visible. \textcolor{black}{\emph{WellScreen} enabled users to compare estimated daily smartphone use with recorded behavior to support digital self-awareness~\cite{Bhat2026DigitalSelfAwareness}, while \emph{MindForecaster}~\cite{Lee2020FutureCentric} supported users in anticipating stress, planning coping strategies, and comparing anticipated with experienced stress. Both systems highlight the value of recognizing prediction discrepancies and drawing on past experiences to form new expectations. However, AI systems research has not examined how to surface relevant personal experiences at subsequent decision points and how AI might facilitate this process. Whereas prior systems focused on daily assessments or advance event planning, FoodBody embeds self-prediction practice at the point of everyday decision-making and centers human self-prediction accuracy as a design and longitudinal evaluation target for personalized AI.} 
\subsection{Eating as Everyday Experimentation}
\label{sec:RelatedWork-Multidimensional}

\textcolor{black}{
Gastroenterological research characterizes \emph{postprandial experience}~\cite{Livovsky2021PostprandialExperience, Nieto2023ComfortMeal} as multidimensional, encompassing \textit{homeostatic sensations} related to food intake regulation (e.g., fullness~\cite{Flint2000AppetiteVAS}) and \textit{hedonic experiences} reflecting the subjective quality of responses to eating (e.g., digestive well-being~\cite{Pribic2018MealPalatability} and mood~\cite{Macht2006EverydayMood}). Experimental studies of meal size have also documented postprandial changes in subjective energy and alertness~\cite{Smith1991MealSize}. Drawing on this work, FoodBody examines five complementary dimensions of post-meal experience (\S\ref{sec:prediction-loop}), distinguishing positive and negative mood because affective research shows these states can co-occur ~\cite{Watson1988PANAS}.}Anticipating these outcomes can be challenging due to the \textcolor{black}{\emph{intrapersonal empathy gap}}, whereby current appetite influences future food choices~\cite{ReadVanLeeuwen1998PredictingHunger}. Interoception, the process of sensing and interpreting one's bodily signals, plays a role in sensing bodily needs~\cite{Simmons2017InteroceptiveEating}. \textcolor{black}{ Interoceptive awareness can vary between people, reflecting distinct tendencies in listening to bodily signals and trusting the body~\cite{Mehling2018MAIA2}. Prior research further identifies alignment between food choices and bodily needs as a key component of intuitive eating~\cite{Tylka2013IES2}.}  

Recognizing and responding to one's bodily state, however, differs from predicting how a food choice will affect it; \textcolor{black}{food choices also involve balancing values such as taste, cost, and convenience~\cite{Connors2001ManagingValues}}, and decision satisfaction is distinct from satisfaction with its outcomes~\cite{HolmesRovner1996SatisfactionDecision}. \textcolor{black}{These perspectives motivate to study whether changes in eating self-regulation, intuitive eating, and interoceptive awareness differ by self-prediction focus (\S\ref{sec:measures-RQ2}).}

\textcolor{black}{Prior HCI systems, such as \emph{FoodScrap} and \emph{Foody Talk}, have supported reflection on everyday eating experiences through meal journaling~\cite{Luo2021FoodScrap,Silva2025FoodyTalk}, while \emph{TummyTrials} enabled structured \textit{self-experiments} to test causal hypotheses about individual food triggers, addressing challenges of maintaining experimental control in everyday life~\cite{Karkar2017TummyTrials}. FoodBody supports \textit{everyday self-experimentation} by helping people form and refine expectations against experiences from naturally occurring choices, without requiring experimental control or causal attribution. Building on Zimmerman's \textit{cyclical model of self-regulation}, which connects forethought, performance, and self-reflection~\cite{Zimmerman2002SelfRegulatedLearner}, we operationalize this cycle in everyday meal decisions and examine learning to anticipate outcomes, improving those outcomes, and developing broader self-regulatory capabilities as distinct forms of learning and change.}

\vspace{-10pt}
\subsection{Personalized AI for Human Learning}
\label{sec:RelatedWork-HumanDevelopment}
\label{sec:related-work-longitudinal}

Recent HCI research has explored sustained LLM-based coaching~\cite{Jorke2026Bloom}, while AI research has developed memory mechanisms for improving personalized responses across interactions~\cite{Huang2026MemPAL}. \textcolor{black}{However, advances in AI capabilities \textit{do not necessarily translate into meaningful benefits for users.} LLM-enhanced nutritional counseling yielded no consistent improvements in dietary adherence, emotional well-being, or engagement~\cite{Li2025LLMsCantHelp}, while research on generative AI for personal health informatics highlighted challenges in obtaining insights aligned with users' needs and goals~\cite{Chopra2025PersonalHealthInformatics}.} Whereas longitudinal personalization often emphasizes what AI can learn about its users, a complementary question is  \textit{what users themselves can learn from the histories available to LLMs.} Research on AI-assisted decision-making has explored ways to preserve people's engagement in their own reasoning, including cognitive-forcing interventions~\cite{Bucinca2021Trust} and systems that build on users' existing decision rationales~\cite{Reicherts2025HelpMeThink}. Work on contrastive explanations further highlights the importance of distinguishing AI-assisted performance from subsequent independent decision-making~\cite{Bucinca2025ContrastiveExplanations}.

\textcolor{black}{Although independent reflection supports learning, people may be limited in what they can recall or generate. In the \emph{Reflection-to-Action} field study, participants drew on past experiences to formulate future plans but reported difficulties generating new alternatives over time, motivating complementary AI support that expands the range of alternatives people consider~\cite{Kim2026BreakingNegativeCycles}.\textit{Just-in-time} personalized AI support may also resurface relevant experiences that people might not spontaneously recall.} FoodBody explores these opportunities through \textit{retrospective} and \textit{prospective} AI support, exploring how different orientations and degrees of AI involvement might complement people's reasoning in everyday decisions.
\begin{figure*}[tp]
    \centering
    \includegraphics[width=0.85\textwidth]{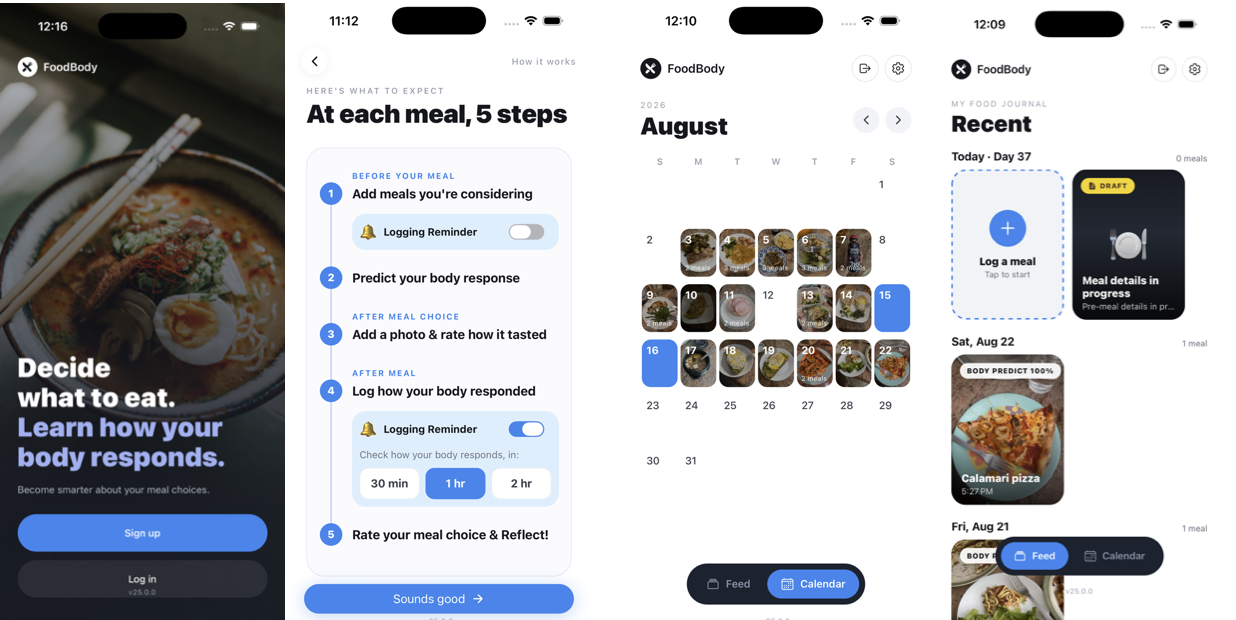}
    \caption{FoodBody interface. From left to right: (a) the login screen; (b) the onboarding screen presenting the five-step prediction--experience--reflection workflow followed for each logged meal; (c) the calendar screen for revisiting previously logged meals; and (d) the main feed screen, where users start new meal records and resume meals in progress.}
    \label{fig:foodbody-interface}
\end{figure*}

\section{FoodBody: System Design}
\label{sec:system-design}

FoodBody is a cross-platform mobile application designed to support human self-prediction in everyday eating decisions through repeated \textit{prediction--experience--reflection} practice (\S\ref{sec:prediction-loop}) and on-demand personalized \textit{Retrospective} and \textit{Prospective} AI support (\S\ref{sec:agents}).

\subsection{Prediction--Experience--Reflection Loop}
\label{sec:prediction-loop}
\textcolor{black}{Building on work connecting personal data to reflection and action~\cite{Li2010StageBased,Kim2026BreakingNegativeCycles} and highlighting the value of preserving predictions for subsequent learning~\cite{MeyvisRatnerLevav2010},} FoodBody structures each meal as a sequence that begins before eating and continues through post-meal reflection (Figure~\ref{fig:foodbody-interface}). FoodBody pairs pre-meal predictions with experienced outcomes, visualizes discrepancies for reflection, and retains each episode as a meal summary (Figure~\ref{fig:meal-summary}) to inform later decisions. As motivated in \S\ref{sec:RelatedWork-Multidimensional}, FoodBody supports two \emph{Outcome Focus} targets: (A) \textbf{Body}, comprising five dimensions of anticipated post-meal experience (fullness, digestive comfort, energy/alertness, positive mood, and negative mood); and (B) \textbf{Decision}, concerning anticipated satisfaction with the meal choice (\S\ref{sec:measures-outcomes}). The interface guides users through five steps:

\begin{figure*}[tp]
    \centering
    \includegraphics[width=\textwidth]{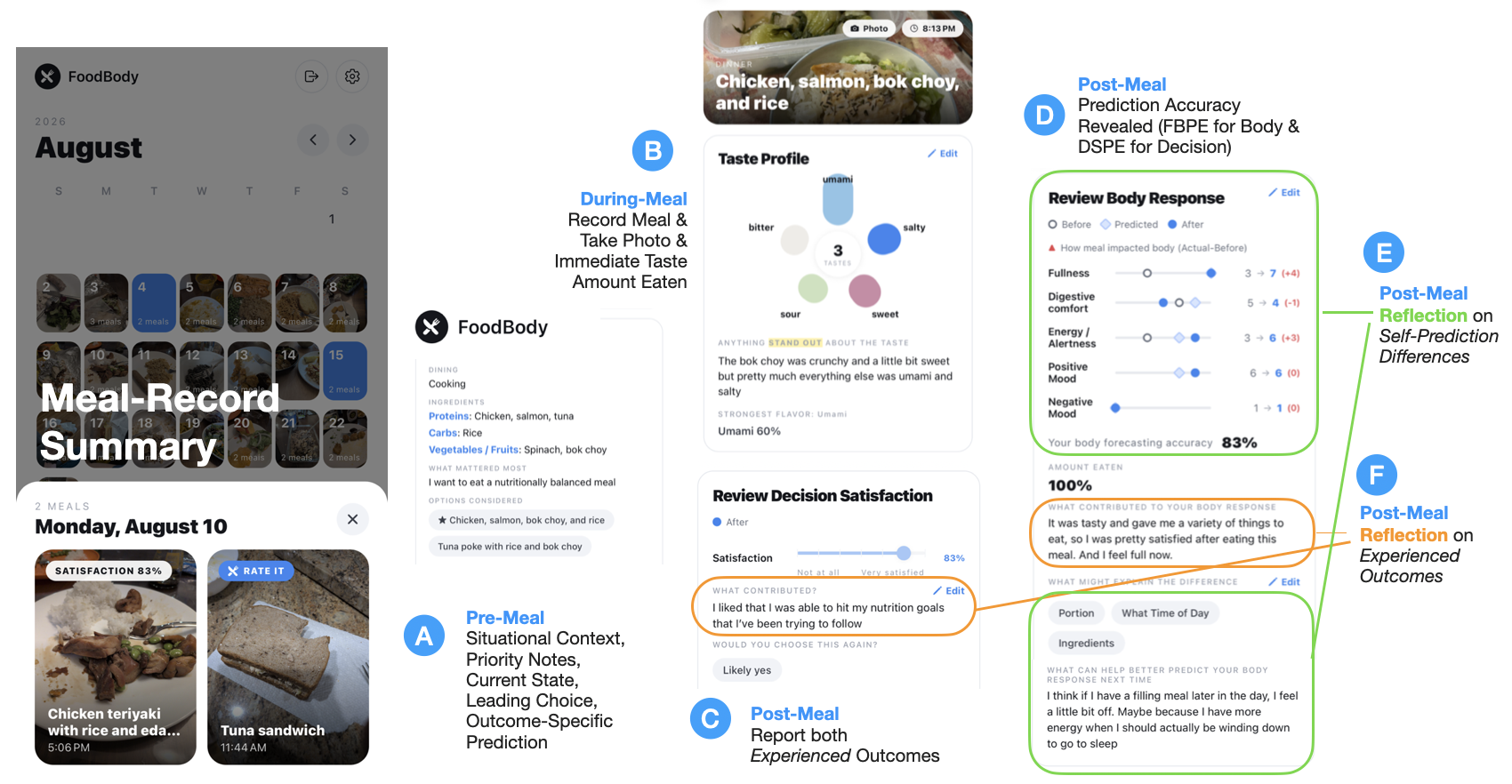}
    \caption{Completed meal summary for the Body condition. After completing the prediction--experience--reflection workflow, participants review summary: pre-meal context and predictions, during-meal taste information, post-meal experienced Body outcomes, reflection on the prediction--experience discrepancy, and decision satisfaction.}
    \label{fig:meal-summary}
\end{figure*}

\begin{figure*}[tp]
    \centering
    \includegraphics[width=\textwidth]{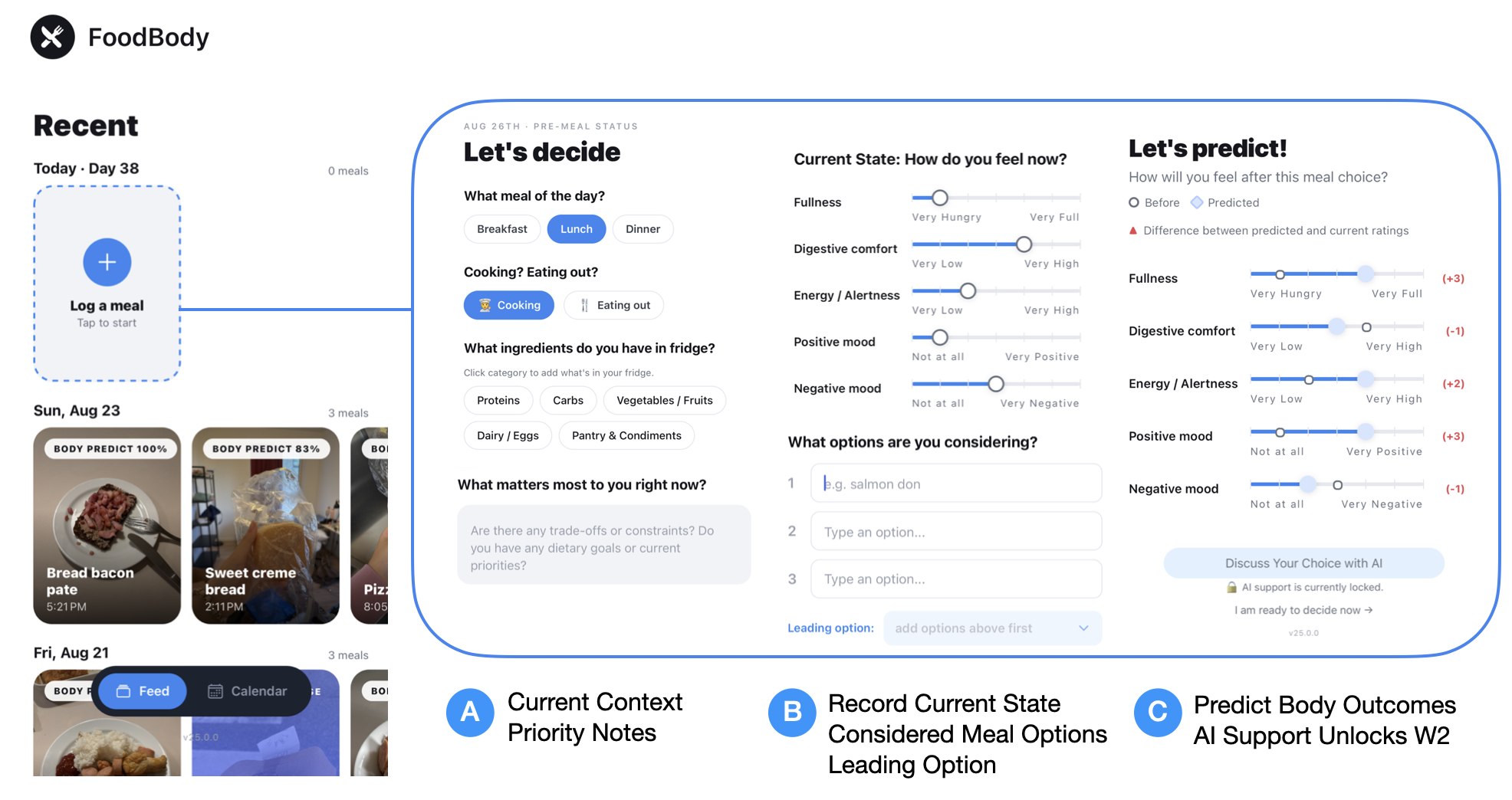}
    \caption{Example pre-meal workflow for the Body condition.
    Participants enter their current meal context, consider meal
    options, and predict outcomes corresponding to their assigned
    Outcome Focus. Body participants additionally report their
    current bodily state, whereas Decision participants predict
    decision satisfaction without rating their current bodily state.
    AI support becomes available during Week~2 (W2).}
    \label{fig:premeal-workflow}
\end{figure*}

\begin{enumerate}[label=\textbf{\arabic*.}, leftmargin=*]
    \item \textbf{Pre-meal: Consider meal options.} Users enter candidate meals, identify a leading option, and describe their current bodily state (A) or decision priorities (B). When relevant, hey can provide available ingredients, menu photo, intended portions, and optional notes about prior meals or snacks not planned through FoodBody (Appendix~\ref{app:agent-implementation}; Figure~\ref{fig:premeal-workflow}).
    \item \textbf{Pre-meal: Predict the outcome.} Users predict either the five Body outcomes (A) or expected decision satisfaction (B) on 1--7 scales before AI support becomes available. \textcolor{black}{Users can revise these predictions during the session and are prompted to make new predictions if change their leading option. Predictions are locked when users finalize their meal choice and before eating.}
    
    \item \textbf{During-meal: Record the meal and immediate taste.} Users record what they ultimately ate, optionally add a photo, and rate its taste. This records the meal choice and immediate experience.
    
    \item \textbf{Post-meal: Report experienced outcomes.} Users in both conditions report all six experienced outcomes, whether they would make the same decision again, \textcolor{black}{and the proportion consumed (25\%, 50\%, 75\%, or 100\%). They can add notes about their experience and contributing factors.}

    \item \textbf{Post-meal: Compare and reflect.} Users review a meal summary visualizing \textit{prediction accuracy} for their Outcome Focus (Figure~\ref{fig:meal-summary}). FoodBody prompts them to reflect what contributed to discrepancies, what their predictions overlooked, and what could inform future predictions.
\end{enumerate}

Across five steps, FoodBody links the decision context, \textit{predicted} outcomes, final choice, \textit{experienced} outcomes, and reflections into a single meal record, and use as user context for AI support (\S\ref{sec:agents}).

\subsection{Personalized AI Support}
\label{sec:agents}

FoodBody uses an off-the-shelf large language model (LLM) to provide personalized support along two dimensions: \textbf{Outcome Focus} (Body vs.\ Decision), aligning \textit{which} self-prediction target to support, and \textbf{Support Orientation} (Retrospective vs.\ Prospective), determining \textit{how} support is provided. Retrospective support (\textsc{LookBack}) surfaces relevant past experiences and patterns, whereas Prospective support (\textsc{LookForward}) suggests alternative actions and forecasts their outcomes. Crossing these two dimensions yields four agent configurations (Table~\ref{tab:agent-design}).

\begin{figure*}[tp]
\centering
\includegraphics[width=\textwidth]{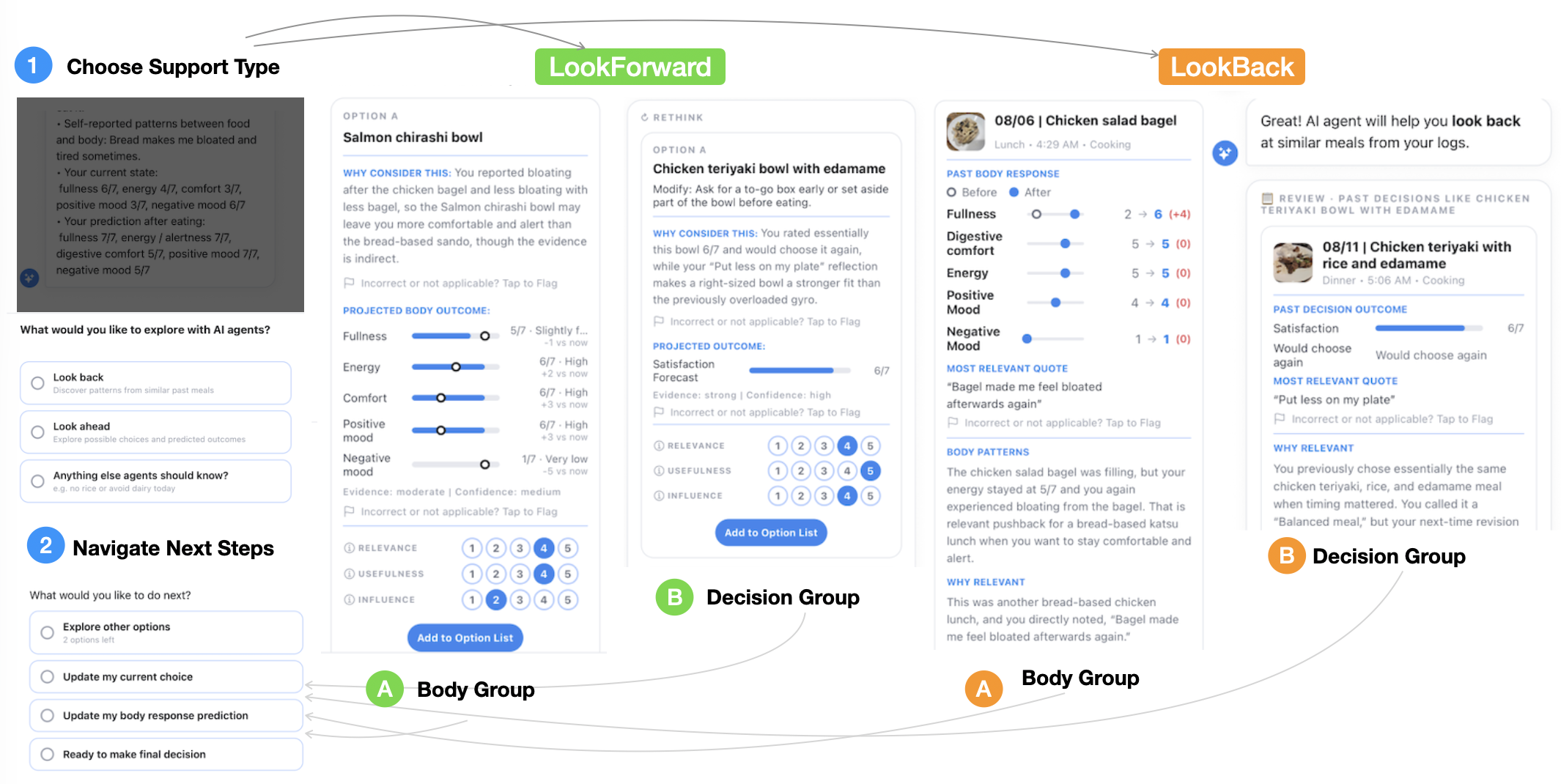}
\caption{Example interactive \textit{support cards} for the four FoodBody agent configurations. From left: selecting a Support Orientation; \textbf{Body--\textsc{LookForward}} suggests actions and forecasts five Body outcomes; \textbf{Body--\textsc{LookBack}} surfaces relevant prior meals and Body-response notes; \textbf{Decision--\textsc{LookForward}} suggests actions and forecasts decision satisfaction; and \textbf{Decision--\textsc{LookBack}} surfaces relevant prior decisions and reflections on their outcomes. Each card explains why the information is relevant and allows users to rate its relevance, usefulness, and influence or flag incorrect information.}
\label{fig:support-cards}
\end{figure*}

\begin{table*}[tp]
\centering
\caption{FoodBody's $2\times2$ personalized agent configurations and corresponding inputs and outputs.}
\label{tab:agent-design}
\scriptsize
\setlength{\tabcolsep}{4pt}
\renewcommand{\arraystretch}{1}

\begin{adjustbox}{max totalsize={\linewidth}{0.84\textheight}}%
\begin{tabularx}{\textwidth}{
@{}p{0.06\textwidth}
p{0.25\textwidth}
p{0.2\textwidth}
X
X@{}}
\toprule
\textbf{Condition}
& \multicolumn{2}{c}{\textbf{Data Inputs}}
& \multicolumn{2}{c}{\textbf{Agent Outputs}} \\
\cmidrule(lr){2-3}
\cmidrule(lr){4-5}

&
\textbf{Current Meal Context}
& \textbf{Relevant Prior Meal History}
& \textbf{\textsc{LookBack} (Retrospective)}
& \textbf{\textsc{LookForward} (Prospective)} \\
\midrule

\textbf{Body}
&
Considered options; current body state; transcribed menu text (optional for restaurant meals); available ingredients (optional for home cooking)
&
Prior meal or choice; experienced Body outcomes; reflection notes
&
Relevant prior episode(s); Body-response patterns or connections; retrieval rationale
&
Up to three possible actions or modifications; forecasts of five Body outcomes; suggestion rationale
\\

\addlinespace[2pt]

\textbf{Decision}
&
Considered options; current decision priorities; transcribed menu text (optional for restaurant meals); available ingredients (optional for home cooking)
&
Prior meal or choice; experienced decision satisfaction; would-choose-again judgment; reflection notes
&
Relevant prior episode(s); decision patterns or connections; retrieval rationale
&
Up to three possible actions or modifications; forecast of decision satisfaction; suggestion rationale
\\

\bottomrule
\end{tabularx}%
\end{adjustbox}

\vspace{2pt}
\parbox{0.98\textwidth}{\footnotesize
\textit{Note.} \textcolor{black}{All agent  receive available personal profile information, including dietary restrictions, allergies, and general cuisine preferences (Appendix~\ref{app:agent-implementation}).}}
\end{table*}

\paragraph{Agent Inputs and Personalization}
\label{sec:agent-inputs}
All four agent configurations use OpenAI's \texttt{gpt-5.6-sol}~\cite{OpenAI2026GPT56Sol}, with inputs and outputs tailored to the user's assigned Outcome Focus and requested Support Orientation (Table~\ref{tab:agent-design}; Appendix~\ref{app:agent-implementation}). \textcolor{black}{Along with the current meal context, agents receive \textit{experienced} outcome ratings and reflection notes from past meal records according to the user's \emph{Outcome Focus}: Decision-focused agents do not receive \textit{experienced} Body outcome ratings, whereas Body-focused agents do not receive \textit{experienced} decision-satisfaction ratings. Human numerical predictions from both current and prior meals are withheld to prevent AI's direct conditioning, but user notes may describe what could have helped to consider for better expectation} \textcolor{black}{User's profile including dietary restrictions and allergies collected during onboarding are appended as hard constraints to mitigate dietary risks, and the transcribed menu from photo and ingredients entered for cooking, when available, was also appended as soft constraints to guide feasible and actionable suggestions. These constraints are prompt-based, without additional post-generation dietary filtering (Appendix~\ref{app:agent-implementation}).}

\paragraph{Retrospective and Prospective Support}
\textsc{LookBack} retrieves meal records \textit{relevant} to the current decision and extract past \textit{experienced} outcome ratings and direct quotes from participants' notes. When no suitable history is available, agents return no match. \textsc{LookForward} generates up to three suggestions (e.g., keep the current option, modify it, or consider an alternative) with corresponding outcome forecasts. Both orientations explain the relevance of their outputs to the current decision. When users invoke \textsc{LookBack} first, its retrieved records also inform subsequent \textsc{LookForward} support, reducing latency. Full prompts and implementation details appear in Appendix~\ref{app:agent-implementation}.

\begin{table}[tp]
\centering
\caption{\textcolor{black}{Definitions of AI support card ratings.}}
\label{tab:card-rating-prompts}
\begin{adjustbox}{max totalsize={\linewidth}{0.8\textheight}}%
\begin{tabular}{@{}lp{0.80\linewidth}@{}}
\toprule
\textcolor{black}{Measure} & \textcolor{black}{Questions shown to participants} \\
\midrule
\textcolor{black}{Relevance} &
\textcolor{black}{``Overall, how relevant was the information in this card to your current situation?''} \\
\textcolor{black}{Usefulness} &
\textcolor{black}{``Overall, how useful was the information in this card for supporting your decision-making?''} \\
\textcolor{black}{Influence} &
\textcolor{black}{``Overall, how much did this card influence what you were considering?''} \\
\bottomrule
\end{tabular}%
\end{adjustbox}
\end{table}

\paragraph{Interaction Timing and User Control}\label{sec:interaction-timing}
Users first record their meal context, considered options, leading choice, and initial predictions. We guided users to record their initial predictions before accessing AI support to encourage users to form their own expectations first. They can then invoke \textsc{LookBack} or \textsc{LookForward} in any order and as often as desired and can add instructions to steer subsequent support. Each agent response appears as an interactive \textit{support card} (Figure~\ref{fig:support-cards}). \textcolor{black}{Both orientations are designed to inform users' reasoning with evidence from their records while leaving final judgment to them. We used off-the-shelf model's capabilities without  fine-tuning for predictive accuracy and left users to judge the correctness of support and decide whether to retain or revise their predictions and meal choices, as in everyday interactions with general-purpose AI. For each card, users rated its \textit{Relevance}, \textit{Usefulness}, and \textit{Influence}, or flagged it as incorrect or inapplicable(\S\ref{sec:measures-RQ3}; Table~\ref{tab:agent-design}).}

\begin{table}[b]

\caption{Participant demographics for the analytic sample ($N=34$), based on matched screening data (\S\ref{sec:participants}).}
\label{tab:participant-demographics}
\centering
\small
\setlength{\tabcolsep}{5pt}
\renewcommand{\arraystretch}{0.95}
\begin{adjustbox}{max totalsize={\linewidth}{0.84\textheight}}%
\begin{tabular}{@{}lcc@{}}
\toprule
\textbf{Characteristic}
& \textbf{Body} ($n=16$)
& \textbf{Decision} ($n=18$) \\
\midrule
Age, mean (SD), years
& 23.1 (6.0)
& 27.5 (11.4) \\
Age, range
& 18--38
& 18--58 \\

Female / Male / Non-binary
& 12 / 3 / 1
& 13  / 5 / 0\\

\bottomrule
\end{tabular}%
\end{adjustbox}
\vspace{2pt}
\end{table}

\section{Field Study}
\label{sec:field-study}
We conducted a three-week field study in which participants used FoodBody in their everyday environments. We examined longitudinal changes in self-prediction accuracy and experienced outcomes (RQ1), broader self-regulatory measures (RQ2), and participants' use and perceptions of personalized AI support (RQ3). The study protocol was approved by the university's institutional review board, and all participants provided informed consent.

\subsection{Study Design}
\label{sec:study-design}

The study used a mixed longitudinal design with a randomized between-participants \emph{Outcome Focus} factor (\textbf{Body} vs.\ \textbf{Decision}) and a within-participants \emph{Study Phase} factor (\textbf{W1--W3}): Baseline (W1), AI-Supported (W2), and Post-AI (W3). \textcolor{black}{This design enabled between-condition comparisons while tracking within-participant changes across phases. We introduced a baseline week to establish an initial measure of self-prediction accuracy and accumulate personal meal records to ground personalized AI support in W2, and included a post-AI week to explore whether changes observed during AI support persisted after its withdrawal. While this study captures longitudinal changes before, during, and after access to AI support, it does not isolate the contribution of AI support from continued self-prediction practice (\S\ref{sec:limitations}).}

\paragraph{Outcome Focus.}
Participants were randomly assigned to the Body or Decision condition after screening and before onboarding. \textbf{Body} participants predicted the five Body outcomes, whereas \textbf{Decision} participants predicted subsequent decision satisfaction (\S\ref{sec:measures-outcomes}). \textcolor{black}{Assigning one prediction task per participant allowed tracking accuracy on a consistent task across weeks, with reflection and Week~2 AI support aligned to each task (\S\ref{sec:agents}). Both groups reported six experienced outcomes, enabling between-condition comparisons.}

\paragraph{Study Phase.}
The study comprised three consecutive seven-day phases: \textbf{Week~1 (W1; Baseline)}, without AI support; \textbf{Week~2 (W2; AI-Supported)}, with on-demand support during meal decisions; and \textbf{Week~3 (W3; Post-AI)}, after support was withdrawn (Figure~\ref{fig:study-procedure}). Brief extensions were permitted to meet prespecified weekly completion criteria (\S\ref{par:compensation}). Participants followed the same prediction--experience--reflection workflow throughout (\S\ref{sec:prediction-loop}). \textcolor{black}{In AI-Supported week (W2), both Support Orientations were available on demand (\S\ref{sec:agents}) to explore when and how participants sought each form of support and how they perceived it.}

\subsection{Participants}
\label{sec:participants}

\paragraph{Recruitment and Sample.}
Participants were recruited through university and campus mailing lists and screened for eligibility using an online questionnaire (criteria below). An a priori power analysis using G*Power~\cite{GPowerSoftware} for the $2 \times 3$ Outcome Focus $\times$ Study Week interaction (\S\ref{sec:data-analysis}) indicated a required sample of 36 participants to detect a medium effect (90\% power, $\alpha=.05$). Of the 39 participants enrolled, three withdrew before onboarding, leaving 36 randomly assigned to the Body or Decision condition (18 per condition). Two Body participants withdrew during W1, yielding an analytic sample of 34 participants (16 Body, 18 Decision) with W2 meal records. \textcolor{black}{Of these, 32 contributed to W3 meal analyses (16 Body, 16 Decision; Appendix~\ref{app:analysis-samples}).} Table~\ref{tab:participant-demographics} summarizes participant demographics, \textcolor{black}{and Appendix Table~\ref{tab:participant-flow} reports participant counts by study stage and analysis.}

\paragraph{Screening and Eligibility Criteria.}
Eligibility required participants to be at least 18 years old, sufficiently proficient in English to complete the study activities, have regular access to a compatible smartphone and reliable internet, and report comfort with the required food-logging, body-reflection, and AI-supported study activities. Individuals with a direct relationship to the research team were not eligible. Because the \textit{Self-Regulation of Eating Behavior Questionnaire} (SREBQ; \S\ref{sec:measures-RQ2}) assesses how well people regulate their eating in line with their own intentions, screening required participants to report an intention not to overeat foods they considered tempting and an intention to maintain a healthy diet. To mitigate psychological risks associated with repeated food self-monitoring, we excluded individuals scoring $\geq15$ on the 12-item \textit{Eating Disorder Examination Questionnaire Short (EDE-QS)}~\cite{Gideon2016EDEQS,Prnjak2020EDEQSCutoff}, reporting an eating-disorder diagnosis or treatment within the previous 48 months, or reporting severe food allergies or medically prescribed dietary restriction that could make participation difficult. We informed participants that the study was not intended as a clinical, therapeutic, nutritional, or weight-loss intervention, but as support for everyday meal decision-making and reflection. 

\paragraph{Completion Criteria and Compensation.}~\label{par:compensation}
A study week was considered complete if participants logged at least three meals across three distinct days and completed the corresponding end-of-week questionnaire. W2 additionally \textcolor{black}{instructed users to use} at least five AI-support requests across at least three meals and three distinct days, \textcolor{black}{with a minimum of three AI requests to continue W3.} \textcolor{black}{All 34 participants in the analytic sample requested AI support for at least three distinct meals, 33 received support cards for at least three meals, and 30 made at least five requests (Appendix Tables~\ref{tab:w2-ai-engagement-counts} and~\ref{tab:participant-post-ai-actions}).} Participants unable to meet the completion criteria within the scheduled phase due to circumstances such as illness or travel could receive an extension of up to three days. Beyond these requirements, participants chose when to request AI support, which Support Orientation to invoke, and whether to act on it (\S\ref{sec:interaction-timing}). Participants could receive up to \$100 for completing the three-week study and exit interview, with \$20 per completed week for those who withdrew early.

\subsection{Procedure}
\label{sec:procedure}
\begin{figure*}[tp]
    \centering
    \includegraphics[width=\textwidth]{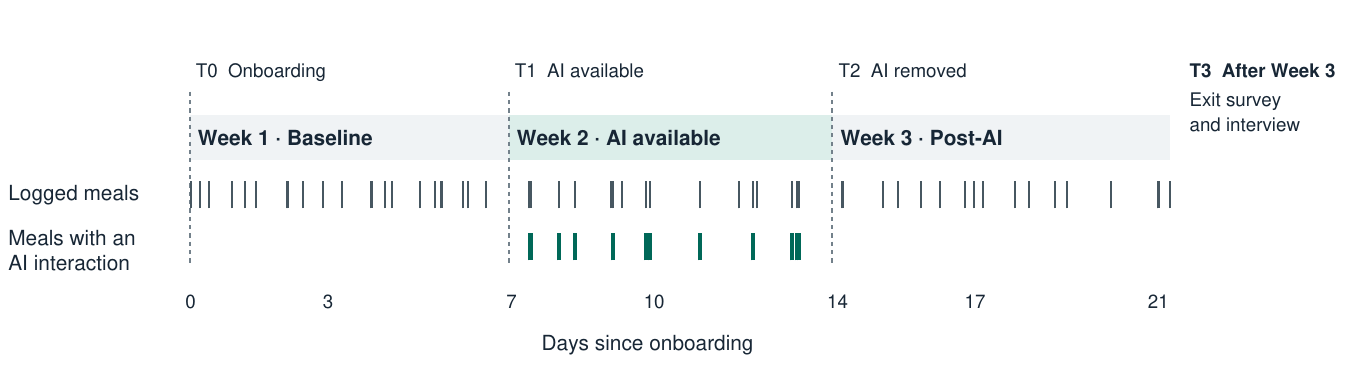}

    \caption{Example timeline from study participant, illustrating the three study phases. Dashed vertical lines mark the participant's final phase boundaries, and vertical meal marks indicate logged meals; darker meal marks denote meals in which AI support was invoked. AI support was available only during Week~2, whereas the prediction--experience--reflection workflow continued across all three phases. Questionnaire assessments were administered at onboarding (T0), after Week~1 (T1), after Week~2 (T2), and following Week~3 (T3). Participants also completed the exit survey and interview within a few days after T3.}
    \label{fig:study-procedure}
\end{figure*}

Figure~\ref{fig:study-procedure} provides an overview of the study procedure. On Day~0, participants attended a remote onboarding session via Zoom, provided informed consent, completed the pre-study questionnaire (T0), and received a tutorial on using FoodBody. Participants then used the app independently across the three Study Phases (\S\ref{sec:study-design}), following the prediction--experience--reflection workflow for each logged meal (\S\ref{sec:prediction-loop}) and receiving post-meal check-in notifications at least 30 minutes after eating. Participants completed questionnaires at the end of W1 (T1) and W2 (T2), with technical support available throughout the study. At the end of the study period, participants received an email inviting them to complete the post-study questionnaire (T3) and schedule a 20--30-minute semi-structured Zoom interview about their experiences with FoodBody and its AI support for everyday meal decisions (Appendix Table~\ref{tab:interview_questions}). \textcolor{black}{One Decision participant who did not meet the W3 meal-logging criterion but used FoodBody for three weeks was excluded from W3 meal analyses but was invited to interview to capture their experiences with FoodBody, including barriers to study completion.}

\subsection{Measures}
\label{sec:measures}

Preregistered measures assessed self-prediction accuracy and experienced outcomes (RQ1), self-reported eating self-regulation, body-guided food choice, and body awareness (RQ2), and AI support engagement and evaluation (RQ3). \textcolor{black}{Meal-level measures were obtained for individual meal records, whereas participant-level measures were calculated or aggregated for each participant.}

\paragraph{Predicted and Experienced Outcomes (RQ1).}
\label{sec:measures-outcomes}

Before each logged meal, participants predicted outcomes corresponding to their assigned Outcome Focus on 1--7 scales. \textcolor{black}{Drawing from research on postprandial experience~\cite{Livovsky2021PostprandialExperience,Nieto2023ComfortMeal}, subjective energy and alertness~\cite{Smith1991MealSize}, and affect~\cite{Watson1988PANAS}, we selected five complementary Body dimensions: fullness, digestive comfort, energy/alertness, positive mood, and negative mood (\S\ref{sec:RelatedWork-Multidimensional}).} Body participants predicted these five outcomes, whereas Decision participants predicted satisfaction with the meal choice itself~\cite{HolmesRovner1996SatisfactionDecision}. After eating, both groups rated all six experienced outcomes on the corresponding 1--7 scales and reported whether they would make the same decision again (yes/no). Measuring the same \textit{experienced} outcomes enabled between-condition comparisons.

\paragraph{Self-Prediction Accuracy (RQ1).}
\label{sec:measures-RQ1}
We operationalized self-prediction accuracy as the discrepancy between participants' predicted and subsequently reported outcomes, with lower prediction error (PE) indicating greater agreement. \emph{Food--Body Prediction Error (FBPE)} is the \textcolor{black}{unweighted} mean absolute PE across the five Body outcomes for Body condition. \textcolor{black}{We used equal weighting to summarize PEs across dimensions measured on a common 1--7 scale, given the lack of an established basis for differential weighting~\cite{Greco2019CompositeIndices}.} \emph{Decision-Satisfaction Prediction Error (DSPE)} is the absolute PE for decision satisfaction for Decision condition. Formally, for participant $i$ and meal $m$, $\mathrm{FBPE}_{im}=\frac{1}{5}\sum_{d=1}^{5}\left|P_{imd}-A_{imd}\right|$ and $\mathrm{DSPE}_{im}=\left|P^{\mathrm{sat}}_{im}-A^{\mathrm{sat}}_{im}\right|$, where $P$ and $A$ denote \textit{predicted} and \textit{experienced} ratings, respectively, and $d$ indexes the five Body outcomes. \textcolor{black}{Across all study phases, PEs were calculated by pairing the final \textit{predicted} outcomes locked before consumption, incorporating any revisions during the decision-making session, with subsequently reported \textit{experienced} outcomes. FBPE required paired ratings for all five Body outcomes, whereas DSPE required paired decision-satisfaction ratings (Appendix~\ref{app:analysis-samples}).}

\paragraph{Broader Self-Regulatory Measures (RQ2).}
\label{sec:measures-RQ2}
To examine changes beyond self-prediction (\S\ref{sec:RelatedWork-Multidimensional}), we assessed eating self-regulation, body-guided food choice, and interoceptive awareness. The five-item \emph{Self-Regulation of Eating Behaviour Questionnaire} (SREBQ)~\cite{Kliemann2016SREBQ}, assessing perceived ability to regulate eating in line with one's intentions, was administered at T0--T3. The \emph{Intuitive Eating Scale--2} (IES-2)~\cite{Tylka2013IES2} was administered at T0 and T3, with a focus on its \emph{Body--Food Choice Congruence} (BFCC) subscale, which assesses alignment between food choices and bodily needs. We also assessed two subscales of the \emph{Multidimensional Assessment of Interoceptive Awareness, Version 2} (MAIA-2)~\cite{Mehling2018MAIA2} at T0 and T3: \emph{Body Listening}, which assesses listening to bodily signals for insight, and \emph{Trusting}, which assesses experiencing one's body as safe and trustworthy. \textcolor{black}{Cronbach's $\alpha$ estimates for all measures at each assessment are reported in Appendix Table~\ref{tab:app-rq3-reliability}.}

\paragraph{AI Engagement and Support Evaluation (RQ3).}
\label{sec:measures-RQ3}
\textcolor{black}{We defined a successful AI request as when \textsc{LookBack} or \textsc{LookForward} agent successfully returned at least one support card.} For each participant, we calculated three Week~2 engagement measures from system logs: (1) the proportion of logged meals with at least one successful AI support requested, (2) successful requests per logged meal, and (3) the proportion of successful requests that were Prospective (\textsc{LookForward}). \textcolor{black}{Participant-level meal coverage and request attempts are reported in Appendix Table~\ref{tab:participant-meal-coverage}, with successful and unavailable requests summarized in Appendix Table~\ref{tab:w2-ai-engagement-counts}.} Participants could rate each support card's \emph{Relevance}, \emph{Usefulness}, and \emph{Influence} on separate 1--5 scales (Figure~\ref{fig:support-cards}), assessing relevance to the current situation, usefulness for decision-making, and influence on what they considered, respectively. Users were also allowed to flag any response as incorrect or inapplicable. The corresponding rating definitions were displayed alongside each scale (Table~\ref{tab:card-rating-prompts}).

\subsection{Analysis}
\label{sec:data-analysis}
The analysis plan was preregistered on AsPredicted~\cite{AsPredicted} after data collection began, following limited data inspection to monitor \textcolor{black}{progress (meal-logging completion) and safety (flagged AI support cards)}, but before conducting the reported analyses. Analyses not specified in the preregistration were treated as exploratory. \textcolor{black}{In this manuscript, we reordered the RQs for narrative clarity while retaining the preregistered hypothesis labels. Each analysis used all available eligible observations for its outcome. Meal records were assigned to study weeks using participant-specific phase boundaries, retaining eligible records under each participant's assigned condition. Participant flow, analysis samples, and workflow coverage are detailed in Appendix~\ref{app:analysis-samples} and Appendix Table~\ref{tab:participant-meal-coverage}.} We used linear mixed-effects models (LMMs) for longitudinal analyses to account for repeated observations within participants and accommodate unequal numbers of observations~\cite{LairdWare1982RandomEffects,GueorguievaKrystal2004MixedModels}. \textcolor{black}{For LMMs, we report estimated contrasts ($\hat{\beta}$), 95\% confidence intervals, and $p$-values, with Holm adjustment where specified.} Unless otherwise specified, all tests were two-sided with $\alpha=.05$.

\paragraph{Self-Prediction Accuracy (RQ1).} \textcolor{black}{Because FBPE and DSPE capture prediction errors for distinct outcome constructs, we examined longitudinal changes \textit{within} each condition rather than directly comparing prediction accuracy between conditions.} To test H1-a (FBPE) and H1-b (DSPE), we analyzed meal-level prediction errors using separate LMMs with Study Week (W1--W3) as a categorical fixed effect and participant as a random intercept. W2--W1 and W3--W1 were the preregistered baseline comparisons, and W3--W2 was additionally examined to characterize change after AI support was removed. Holm correction~\textcolor{black}{\cite{Holm1979SequentiallyRejective}} was applied across the two baseline comparisons separately for FBPE and DSPE. \textcolor{black}{To examine dimension-specific changes that may be obscured by aggregation,} we additionally analyzed the five Body PEs using corresponding LMMs, with Holm correction across the five dimensions within each week comparison.

\paragraph{Experienced Outcomes (RQ1).} To test whether changes in \textit{experienced} outcomes differed between the two Outcome Focus conditions, each of the five \textit{experienced} Body outcomes was analyzed using a separate LMM with Study Week, Outcome Focus, and their interaction as fixed effects and participant as a random intercept. Preregistered interaction comparisons tested whether W2--W1 and W3--W1 changes differed between the Body and Decision conditions, with W3--W2 additionally examined; Holm correction was applied across the five Body outcomes within each comparison (H1-c). Experienced decision satisfaction was analyzed using a corresponding LMM with the same fixed effects and preregistered comparisons (H1-d). 

\paragraph{Self-Regulatory Measures (RQ2).} SREBQ was analyzed across the four assessment times (T0--T3) using an LMM with Assessment Time as a categorical fixed effect and participant as a random intercept. The T3--T0 contrast tested the preregistered pre-to-post increase (H3-a), while T1--T0, T2--T1, and T3--T2 were examined as secondary contrasts. IES-2 Body--Food Choice Congruence (H3-b) and MAIA-2 Body Listening and Trusting (H3-c) were analyzed from T0 to T3 using separate LMMs with Assessment Time as a fixed effect and participant as a random intercept; Holm correction was applied across the two MAIA-2 outcomes. The overall IES-2 score and remaining IES-2 subscales were examined exploratorily for pre-to-post change (Appendix Table~\ref{tab:app-rq3-ies2}). We also explored whether pre-to-post changes in SREBQ, Body--Food Choice Congruence, Body Listening, and Trusting differed between the Body and Decision conditions using corresponding LMMs with Assessment Time, Outcome Focus, and their interaction as fixed effects.

\paragraph{AI Engagement and Support Evaluation (RQ3).}
For H2-a, we averaged each participant's Week~2 card ratings separately for each Support Orientation. Among participants who rated both orientations, we compared these means using paired Wilcoxon signed-rank tests, with Holm correction across Relevance, Usefulness, and Influence. \textcolor{black}{The primary analysis included all rated cards and was repeated after excluding flagged cards (Appendix Table~\ref{tab:app-rq2-flag-sensitivity}).} We also examined the mean of the three ratings as an exploratory Perceived Support composite. For H2-b, we compared the three participant-level engagement measures between Body and Decision using Mann--Whitney $U$ tests, with Holm correction across the three measures. \textcolor{black}{As additional exploratory analyses, we examined recorded prediction revisions and changes in leading meal options following AI card displays (Appendix Table~\ref{tab:participant-post-ai-actions}).}

\paragraph{Thematic Analysis.}
We conducted a hybrid deductive--inductive codebook thematic analysis of post-study interview transcripts~\cite{BraunClarke2021}. The first author conducted all interviews and developed initial codebook informed by the research questions, study design, and recurring interview patterns. Two other authors reviewed the codebook and independently coded the transcripts, adding codes inductively as new patterns emerged. \textcolor{black}{These three researchers met throughout the analysis to discuss coding differences, refine the codebook, and develop higher-level themes. Consistent with codebook thematic analysis~\cite[p.~39]{BraunClarke2021}, coding differences were resolved through discussion rather than calculating an intercoder agreement coefficient.}

\section{Results}
\label{sec:results}

We analyzed data from 34 participants (16 Body, 18 Decision; \S\ref{sec:participants}; Appendix Table ~\ref{tab:participant-flow}). \textcolor{black}{Each analysis included all available eligible observations (\S\ref{sec:data-analysis}), with sample sizes reported in the corresponding subsections (Appendix~\ref{app:analysis-samples}).}

\subsection{RQ1 --- Changes in Self-Prediction Accuracy and Experienced Outcomes} \label{sec:results-rq1}
\textcolor{black}{Analyses of experienced outcomes used available post-meal ratings. Of the 1,011 retained meal records, 951 contained the paired predicted-experienced ratings (522 FBPE, 429 DSPE) required to calculate \textit{prediction error (PE)} (\S\ref{sec:measures-RQ1}; Appendix~\ref{app:analysis-samples}).}

\begin{figure*}[tp]
\centering
\includegraphics[width=\textwidth]{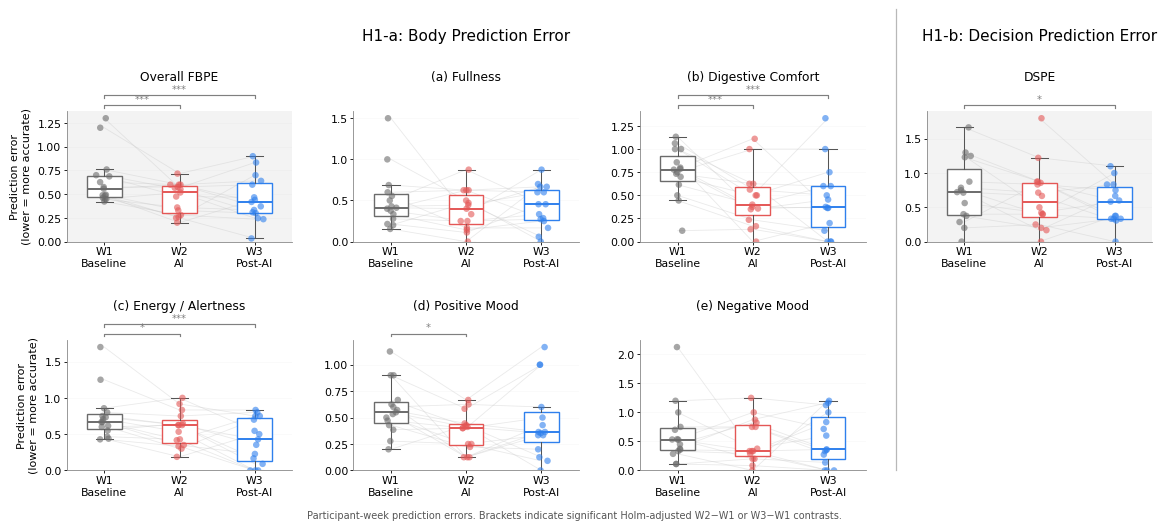}
\caption{Self-prediction error across study weeks. H1-a shows overall Food--Body Prediction Error (FBPE) and the five dimension-specific Body prediction errors in the Body condition; H1-b shows Decision-Satisfaction Prediction Error (DSPE) in the Decision condition. Points and boxplots show participant-week mean errors, with lines linking repeated observations from the same participant. Each panel uses its own observed y-axis range. Brackets denote significant planned W2--W1 or W3--W1 contrasts after the prespecified Holm correction. Lower values indicate greater prediction accuracy.}
\label{fig:rq1-primary}
\end{figure*}

\paragraph{Body Prediction Error Was Significantly Lower at W2 and W3 Relative to Baseline (W1).} Across 522 meal-level observations from 16 Body participants, Food--Body Prediction Error (FBPE) was significantly lower at W2 than W1 ($\hat{\beta}=-0.154$, $p_{\mathrm{Holm}}<.001$) and at W3 than W1 ($\hat{\beta}=-0.165$, $p_{\mathrm{Holm}}<.001$; Figure~\ref{fig:rq1-primary}; Table~\ref{tab:rq1-prediction}), supporting H1-a. FBPE did not differ significantly between W2 and W3 ($p=.790$). At the dimension level, after Holm correction, digestive-comfort PE was significantly lower at both W2 and W3 relative to W1, positive-mood PE at W2, and energy/alertness PE at W3. Neither baseline contrast was significant for fullness or negative-mood PE (Table~\ref{tab:rq1-prediction}).

\begin{table*}[tp]
\centering
\caption{Preregistered baseline contrasts for prediction error. Negative estimates indicate lower absolute prediction error (greater accuracy). FBPE and DSPE are Holm-corrected within their respective two-contrast baseline comparison families; Body component errors are Holm-corrected across the five dimensions within each baseline comparison.}
\label{tab:rq1-prediction}
\small
\setlength{\tabcolsep}{4pt}

\begin{adjustbox}{max totalsize={\linewidth}{0.84\textheight}}%
\begin{tabular}{@{}lcccc@{}}
\toprule
\textbf{Outcome}
& \textbf{W2--W1 estimate [95\% CI]}
& \textbf{Holm-adjusted $p$}
& \textbf{W3--W1 estimate [95\% CI]}
& \textbf{Holm-adjusted $p$} \\
\midrule

\textbf{Overall FBPE}
& $-0.154,[-0.228,-0.080]$
& $<.001^{***}$
& $-0.165,[-0.248,-0.083]$
& $<.001^{***}$ \\

\quad Fullness
& $-0.093,[-0.204,0.019]$
& $.207$
& $-0.064,[-0.188,0.059]$
& $.611$ \\

\quad Digestive comfort
& $-0.274,[-0.415,-0.132]$
& $<.001^{***}$
& $-0.284,[-0.441,-0.127]$
& $.002^{**}$ \\

\quad Energy / alertness
& $-0.171,[-0.311,-0.031]$
& $.051$
& $-0.251,[-0.406,-0.096]$
& $.006^{**}$ \\

\quad Positive mood
& $-0.185,[-0.308,-0.062]$
& $.013^{*}$
& $-0.159,[-0.296,-0.023]$
& $.066$ \\

\quad Negative mood
& $-0.044,[-0.228,0.141]$
& $.644$
& $-0.071,[-0.275,0.133]$
& $.611$ \\

\midrule

\textbf{Decision satisfaction (DSPE)}
& $-0.186,[-0.353,-0.020]$
& $.029^{*}$
& $-0.246,[-0.437,-0.055]$
& $.023^{*}$ \\

\bottomrule
\end{tabular}%
\end{adjustbox}

\vspace{2pt}
\parbox{\textwidth}{\footnotesize
\textit{Note.} $^{*}p<.05$, $^{**}p<.01$, $^{***}p<.001$. Significance markers are based on Holm-adjusted $p$-values.}
\end{table*}

\paragraph{Decision Prediction Error Was Significantly Lower at W2 and W3 Relative to Baseline (W1).} Across 429 meal-level observations from 18 Decision participants, Decision-Satisfaction Prediction Error (DSPE) was significantly lower at W2 than W1 ($\hat{\beta}=-0.186$, $p_{\mathrm{Holm}}=.029$) and at W3 than W1 ($\hat{\beta}=-0.246$, $p_{\mathrm{Holm}}=.023$; Figure~\ref{fig:rq1-primary}; Table~\ref{tab:rq1-prediction}), supporting H1-b. DSPE did not differ significantly between W2 and W3 ($p=.538$).

\begin{table*}[tp]
\centering
\caption{Between-condition differences in experienced-outcome change. Estimates are Decision-minus-Body differences in W2--W1 and W3--W1 change, with model-based 95\% confidence intervals. For the five Body outcomes (H1-c), $p$-values are Holm-adjusted within each temporal comparison; decision satisfaction (H1-d) is tested separately. Positive estimates indicate a larger increase in the Decision condition.}
\label{tab:rq1-experienced}
\small
\setlength{\tabcolsep}{4.2pt}

\begin{adjustbox}{max totalsize={\linewidth}{0.84\textheight}}%
\begin{tabular}{@{}lcccc@{}}
\toprule
\textbf{Experienced outcome}
& \textbf{W2--W1 estimate [95\% CI]}
& \textbf{$p$}
& \textbf{W3--W1 estimate [95\% CI]}
& \textbf{$p$} \\
\midrule

\multicolumn{5}{@{}l}{\textbf{Body outcomes (H1-c)}} \\

\quad Fullness
& $-0.161\,[-0.401,0.079]$
& $.942$
& $-0.098\,[-0.369,0.172]$
& $.985$ \\

\quad Digestive comfort
& $-0.193\,[-0.492,0.105]$
& $.942$
& $-0.168\,[-0.504,0.169]$
& $.985$ \\

\quad Energy / alertness
& $-0.122\,[-0.409,0.166]$
& $1.000$
& $-0.027\,[-0.351,0.297]$
& $.985$ \\

\quad Positive mood
& $-0.002\,[-0.259,0.255]$
& $1.000$
& $0.271\,[-0.019,0.561]$
& $.336$ \\

\quad Negative mood
& $0.125\,[-0.162,0.411]$
& $1.000$
& $-0.248\,[-0.571,0.075]$
& $.532$ \\

\midrule

\multicolumn{5}{@{}l}{\textbf{Decision outcome (H1-d)}} \\

\quad Decision satisfaction
& $0.386\,[0.093,0.679]$
& $.010^{*}$
& $0.508\,[0.178,0.838]$
& $.003^{**}$ \\

\bottomrule
\end{tabular}%
\end{adjustbox}

\vspace{2pt}
\parbox{0.98\textwidth}{\footnotesize
\textit{Note.} $^{*}p<.05$, $^{**}p<.01$, $^{***}p<.001$. Significance markers reflect the inferential tests reported in the table.}
\end{table*}

\paragraph{Decision Satisfaction Increased More in the Decision Condition, Whereas Changes in Body Outcomes Did Not Differ Significantly Between Conditions.} Beyond prediction accuracy, we examined whether experienced outcomes changed differently between the \textit{Outcome Focus} conditions. None of the Study Week $\times$ Outcome Focus contrasts for the five experienced Body outcomes was significant after Holm correction for either baseline comparison (H1-c). In contrast, changes in experienced decision satisfaction were significantly more positive in the Decision condition than in the Body condition from W1 to W2 ($\hat{\beta}=0.386$, $p=.010$) and from W1 to W3 ($\hat{\beta}=0.508$, $p=.003$; H1-d; Table~\ref{tab:rq1-experienced}).

\subsection{RQ2 --- Broader Self-Regulatory Change}
\label{sec:results-rq3}

\textcolor{black}{Analyses used available questionnaire responses at the assessment times specified in \S\ref{sec:measures-RQ2}, with paired sample sizes reported for each contrast in Table~\ref{tab:rq3-focal}.}

\begin{table*}[tp]
\centering
\caption{Changes in the focal RQ2 self-report measures across the study. SREBQ was assessed at T0--T3, while Body--Food Choice Congruence, MAIA-2 Body Listening, and MAIA-2 Trusting were assessed at T0 and T3.}
\label{tab:rq3-focal}
\small
\setlength{\tabcolsep}{4.5pt}

\begin{adjustbox}{max totalsize={\linewidth}{0.84\textheight}}%
\begin{tabular}{@{}llrll@{}}
\toprule
\textbf{Measure}
& \textbf{Contrast}
& \textbf{$n_{\mathrm{paired}}$}
& \textbf{$\hat{\beta}$ [95\% CI]}
& \textbf{$p$} \\
\midrule

SREBQ
& T3--T0
& 32
& $0.115\,[-0.017,0.247]$
& $.087$ \\

SREBQ
& T2--T1 (secondary)
& 32
& $0.164\,[0.032,0.296]$
& $.015^{*}$ \\

IES-2 BFCC
& T3--T0
& 32
& $0.147\,[0.015,0.279]$
& $.029^{*}$ \\

MAIA-2 Body Listening
& T3--T0
& 31
& $0.002\,[-0.345,0.349]$
& $.990^{\dagger}$ \\

MAIA-2 Trusting
& T3--T0
& 31
& $-0.071\,[-0.268,0.126]$
& $.961^{\dagger}$ \\

\bottomrule
\end{tabular}%
\end{adjustbox}

\vspace{2pt}
\parbox{0.97\textwidth}{\footnotesize
\textit{Note.} $^{*}p<.05$. $^{\dagger}$Holm-adjusted across MAIA-2 Body Listening and Trusting. \textcolor{black}{$n_{\mathrm{paired}}$ denotes the number of participants with valid scores at both assessment times in the corresponding contrast.}}
\end{table*}

\paragraph{Eating Self-Regulation Increased from T1 to T2, but Not Over the Full Study.}  SREBQ did not change significantly from T0 to T3 ($\hat{\beta}=0.115$, $p=.087$; H3-a). However, the secondary T2--T1 contrast indicated a significant increase in SREBQ scores during the AI-supported week ($\hat{\beta}=0.164$, $p=.015$; Table~\ref{tab:rq3-focal}).  %

\paragraph{Body--Food Choice Congruence Increased from T0 to T3, but Body Awareness Did Not Change Significantly.}
On average, Body--Food Choice Congruence increased significantly from pre- to post-study ($p=.029$, $\hat{\beta}=0.147$; H3-b; Table~\ref{tab:rq3-focal}). In an exploratory analysis, the overall IES-2 score also increased ($\hat{\beta}=0.110$, unadjusted $p=.032$; Appendix Table~\ref{tab:app-rq3-ies2}). Neither MAIA-2 Body Listening nor Trusting changed significantly after Holm correction (H3-c; Table~\ref{tab:rq3-focal}). Exploratory analyses detected no significant between-condition differences in pre-to-post change across the four self-regulatory measures.

\subsection{RQ3 --- AI Support for Self-Prediction}
\label{sec:results-rq2}

\textcolor{black}{We assessed perceived support and AI engagement using Week~2 card ratings and interaction logs (\S\ref{sec:measures-RQ3}).}

\begin{figure*}[tp]
\centering
\includegraphics[width=\textwidth]{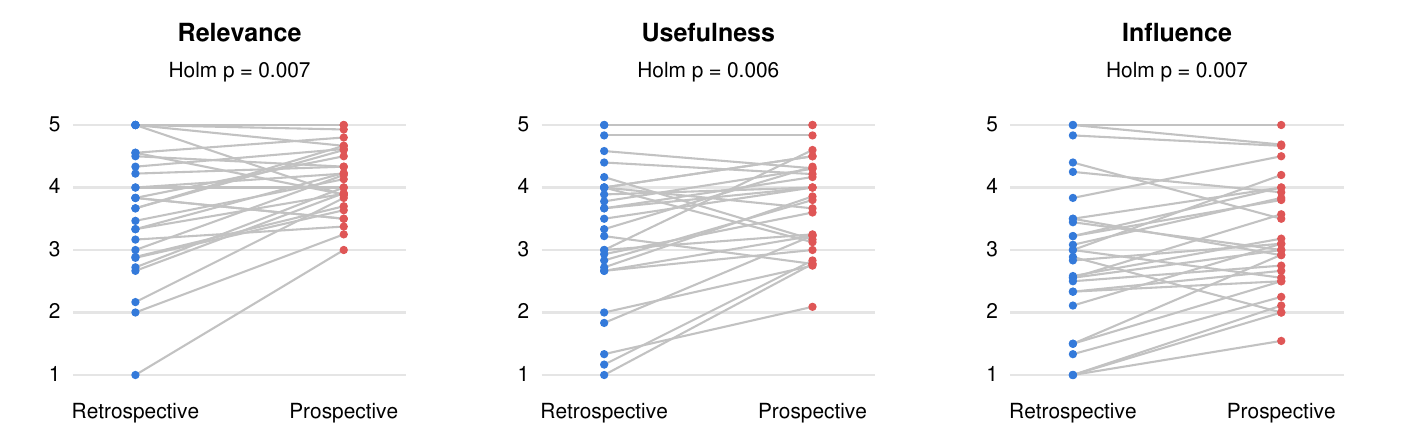}
\caption{\textcolor{black}{AI support ratings in Week~2 ($N=29$ who rated both orientations). Each line connects one participant's mean \textit{Retrospective} and \textit{Prospective} card ratings on the 1--5 scale. Panels report Holm-adjusted $p$-values from paired Wilcoxon signed-rank tests.}}
\label{fig:rq2-ratings}
\end{figure*}

\paragraph{Participants Rated Prospective Support Higher.} Among the 29 who rated both orientations, median participant-level ratings were higher for \textit{Prospective} than \textit{Retrospective} support for Relevance (4.13 vs.\ 3.83), Usefulness (3.86 vs.\ 3.50), and Influence (3.10 vs.\ 2.89). Paired Wilcoxon signed-rank tests indicated significantly higher ratings for Prospective support across all three measures after Holm correction ($p_{\mathrm{Holm}}=.007$, $.006$, and $.007$, respectively; H2-a; Figure~\ref{fig:rq2-ratings}). Participants selected which Support Orientation to request at each meal. In an exploratory comparison, the median Perceived Support composite was also higher for Prospective support (3.78 vs.\ 3.53; unadjusted $p=.0013$). Of the 610 support cards recorded in Week~2, 13 were flagged by participants. Excluding flagged cards left the paired sample and median ratings unchanged, and all three comparisons remained significant after Holm correction.

\paragraph{Week~2 AI Engagement Did Not Differ Significantly Between Conditions.}
\textcolor{black}{All 34 participants received AI support during Week~2. Of 261 AI requests across 371 logged meals, 247 returned support cards, covering 221 meals (59.6\%). The median participant-level percentage of meals with AI support was 66.7\% in Body and 61.3\% in Decision.} None of the three engagement measures differed significantly between conditions after Holm correction (all $p_{\mathrm{Holm}}=1.000$; H2-b). \textcolor{black}{Detailed exploratory engagement results not preregistered for this study are provided in Appendix Tables~\ref{tab:w2-ai-engagement-counts} and~\ref{tab:app-rq2-engagement} and Figure~\ref{fig:app-rq2-engagement}. Appendix Table~\ref{tab:participant-post-ai-actions} and Appendix~\ref{app:lookforward-forecast-check} report analysis of prediction revisions and meal-option changes following AI support, and comparisons of AI-forecasted outcomes with experienced outcomes.}

\subsection{Qualitative Findings}
\label{sec:qual-results}

We analyzed post-study interviews from 33 participants (16 Body, 17 Decision; \S\ref{sec:procedure}) to contextualize the quantitative findings, examining participants' perceived learning and experiences relative to prior tools (RQ1 and RQ2), their experiences with both AI Support Orientations, and their desired role for AI (RQ3). 

\begin{table*}[tp]
\centering
\caption{What participants reported learning or changing after three weeks with FoodBody. $N$ indicates unique participants; values in parentheses are participant counts in (Body; Decision). Findings are non-mutually exclusive.}
\label{tab:qual-learning}
\footnotesize
\setlength{\tabcolsep}{2.5pt}
\renewcommand{\arraystretch}{1.06}

\begin{adjustbox}{max totalsize={\linewidth}{0.84\textheight}}%
\begin{tabularx}{\textwidth}{
@{}
>{\raggedright\arraybackslash}p{0.25\textwidth}
>{\raggedright\arraybackslash}p{0.12\textwidth}
X
@{}}
\toprule
\textbf{Themes}
& \textbf{$N$}
& \textbf{Representative quote} \\
\midrule

\multicolumn{3}{@{}l}{\textbf{\textsc{Self-Insight and Self-Understanding}}} \\
\cmidrule(lr){1-3}
\addlinespace[1pt]

\hspace{0.7em} Food decision / eating patterns
& \textbf{23 (11; 12)}
& \textit{``Generally, I like cook the same thing where I eat a lot of, leftovers because, it's very easy for me to do, and I think that's generally like my main motivation.''} (P76408; Body) \\

\hspace{0.7em} Body-response patterns
& \textbf{17 (11; 6)}
& \textit{``Like I, in reflecting, noticed pretty explicitly that, if I eat, a carb heavy lunch, for example, I feel a lot more tired. Like a couple hours later.''} (P91332; Body) \\

\hspace{0.7em} External / contextual influences
& \textbf{14 (8; 6)}
& \textit{``So, this app is asking me, how am I feeling about the choices that I made? And I'm like, it was my kid who wanted hot dogs.''} (P24624; Decision) \\

\hspace{0.7em} Recurring food preferences
& \textbf{9 (2; 7)}
& \textit{``I actually realized I don't eat that much ramen. I thought I did.''} (P89132; Decision) \\

\hspace{0.7em} Little / no meaningful new insight
& \textbf{3 (2; 1)}
& \textit{``I don't think my mood or energy levels changes that much from what I eat or it doesn't change a lot across a period of time because I'm generally pretty consistent about what I eat.''} (P76408; Body) \\

\addlinespace[2pt]
\specialrule{0.7pt}{1pt}{0pt}
\multicolumn{3}{@{}l}{\textbf{\textsc{Changes in Attention and Behavior}}} \\
\cmidrule(lr){1-3}
\addlinespace[1pt]

\hspace{0.7em} Increased attention / deliberation around eating
& \textbf{25 (13; 12)}
& \textit{``It makes you \ldots{} think, do I want this just because of the convenience? Do I want it just because \ldots{} it sounds good?''} (P94757; Decision) \\

\hspace{0.7em} Explicit habit / action change
& \textbf{4 (3; 1)}
& ``I'm more likely to just stop eating because I know I'm gonna have to rate it later.'' (P53197; Circle)\\

\bottomrule
\end{tabularx}%
\end{adjustbox}
\end{table*}

Participants most commonly described that Foodbody made them \textbf{pay closer attention to eating choices and to external factors they had previously considered less explicitly (Table~\ref{tab:qual-learning}).} Twenty-five participants (13 Body; 12 Decision) described increased attention or deliberation around eating. As one participant explained: \textit{``It makes you think, do I want this just because of the convenience? Do I want it just because it sounds good?''} (P94757; Decision). Others became more aware of motivations underlying familiar eating routines: \textit{``But I wasn't aware of, some of the thought processes I have around food, things like being really compulsive about making sure not to waste anything, and eating leftovers over and over because I don't like to throw away food''} (P84937; Decision). \textbf{This increased attention often accompanied more specific observations about their eating}; twenty-three participants (11 Body; 12 Decision) reported noticing recurring patterns in their eating choices and behaviors. These included choosing what was easiest, repeatedly eating leftovers, delaying decisions until the last minute, or continuing to eat because food was already on the plate. Fourteen participants (8 Body; 6 Decision) also recognized contextual influences on their choices, including workload, social setting, upcoming activities, and leftovers. 

Seventeen participants (11 Body; 6 Decision) noticed patterns in food-body relationship. For example, one participant described wanting more food at lunch but being surprised by \textit{``how quickly full I would get around dinner time or that I don't want to eat as much around breakfast and dinner time.''} (P65173; Body), and another mentioned, `seeing patterns of, like, what foods make me feel more alert after versus what foods kind of put me into a food coma after.' Several also mentioned instances where they reflected whether these differences were due to portion size, ingredients, or eating speed. Another similarly said FoodBody made them consider `how full I felt, and digestive comfort,'' which they `hadn't really, ever considered.'' (P44359; Body) Nine participants (2 Body; 7 Decision) also \textbf{noticed new insights about their food preferences, differing from their assumptions before joining the study.} One participant in the Decision condition said, \textit{``I actually realized I don't eat that much ramen. I thought I did''} (P89132; Decision). 

\textbf{While not many, four participants (3 Body; 1 Decision) described a concrete habit or action change during the study.} One participant pointed out surfacing ingredients helped: \textit{``since every time it asks to log available ingredients like vegetable, protein, and carbs, and there are 3 categories. So I purposely try to balance it \dots pick something from each one.''} (P35832; Body). Others described how portion-related AI suggestions reminded them to stop eating when full. In contrast, three participants (2 Body; 1 Decision) described little or no new insight from AI. Overall, participants more often described becoming intentional in eating choices or recognizing recurring patterns that helped them judge.

\begin{table*}[tp]
\centering
\caption{How participants described Retrospective and Prospective AI support. $N$ indicates unique participants; values in parentheses are Body; Decision. Orientation-leaning categories are mutually exclusive; other findings are non-mutually exclusive.}
\label{tab:qual-orientation}
\footnotesize
\setlength{\tabcolsep}{4pt}
\renewcommand{\arraystretch}{1.06}

\begin{adjustbox}{max totalsize={\linewidth}{0.84\textheight}}%
\begin{tabularx}{\textwidth}{@{}p{0.20\textwidth}lX@{}}
\toprule
\textbf{Finding}
& \textbf{$N$}
& \textbf{Representative quote} \\
\midrule

\multicolumn{3}{@{}l}{\textbf{\textsc{Support Orientation Preference}}} \\
\cmidrule(lr){1-3}
\addlinespace[1pt]

\hspace{0.7em}LookForward Agents
& \textbf{15 (6; 9)}
& \textit{``I think, the, the future looking button, more often than looking back \ldots{} but I was only able to do that if I was going out at a restaurant versus if I'm home, and I only really have, a set number of ingredients to work with.''} (P40578; Decision) \\

\hspace{0.7em}LookBack Agents
& \textbf{13 (7; 6)}
& \textit{``I tended, I think, to use the look back. And yeah, in the week 2 is mainly like I would use it in the morning before like I went on my run \ldots{} should I add like another food or should I not eat as much of this food before my run?''} (P53197; Body) \\

\hspace{0.7em}No clear preference
& \textbf{5 (3; 2)}
& \textit{``I thought they were quite similar, and, I don't know, maybe it's like, in my mind, I didn't really distinguish them because they're using like the same information, and I'm using them to make the same decision.''} (P53197; Body) \\

\addlinespace[2pt]
\specialrule{0.7pt}{1pt}{0pt}
\multicolumn{3}{@{}l}{\textbf{\textsc{LookBack Agents: Retrospective Support}}} \\
\cmidrule(lr){1-3}
\addlinespace[1pt]

\hspace{0.7em}Recalled relevant prior experiences
& \textbf{18 (11; 7)}
& \textit{``I was having, making an omelet for breakfast, and then, I think, because I wrote down that I put dairy, or, a mixed dairy into the eggs, it brought up cottage cheese that I had, a few days before.''} (P65173; Body) \\

\hspace{0.7em}Surfaced new patterns / connections
& \textbf{7 (2; 5)}
& \textit{``when I did the, AI guided week and it was able to sort of recall sort of bits from that, it would say like, oh, typically when you eat a meal like this, your energy actually ends up a little higher. And I was like, oh, I didn't, I wouldn't have known that if I didn't have this like logging system.''} (P41332; Body) \\

\hspace{0.7em}Limited by sparse relevant history
& \textbf{7 (5; 2)}
& \textit{``I actually kind of wish that I had the AI featured now, because I would be more interested in looking back now versus like a week and a half ago \ldots{} I have so many more meals logged now, like a wider variety of meals that I feel like it would actually be able to give me some interesting insights.''} (P41332; Body) \\

\addlinespace[2pt]
\specialrule{0.7pt}{1pt}{0pt}
\multicolumn{3}{@{}l}{\textbf{\textsc{LookForward Agents: Prospective Support}}} \\
\cmidrule(lr){1-3}
\addlinespace[1pt]

\hspace{0.7em}Actionable meal modifications
& \textbf{22 (13; 9)}
& \textit{``I think it was the pork chop meal I had. It, gave me advice to, actually, taking a smaller portion for what I was eating and, I ended up doing that and, it helped with, digestion.''} (P89132; Decision) \\

\hspace{0.7em}Forecast likely outcomes
& \textbf{11 (9; 2)}
& \textit{``And then it would be like, hey, also think about which of these 4 is gonna, make you feel really tired after the meal or like, sometimes when you eat super spicy foods, your stomach hurts.''} (P41332; Body) \\

\hspace{0.7em}Surfaced new meal / action ideas
& \textbf{6 (3; 3)}
& \textit{``But yeah, it was instances where it would suggest something a lot of the time that like I either hadn't thought of in the moment, but I could make with what I had or was available to me based on like stuff I had said.''} (P91332; Body) \\

\hspace{0.7em}Limited by constrained / decided choices
& \textbf{12 (5; 7)}
& \textit{``But it would pull it out for, breakfast, where, typically, I don't make as much of an effort to eat at least one vegetable because I'm eating, I don't know, cereal or something \ldots{} So, it's like, I'm not gonna put a vegetable in my cereal, AI.''} (P84937; Decision) \\

\hspace{0.7em}Generic or repetitive
& \textbf{7 (3; 4)}
& \textit{``Yeah, I remember. It's just like, so in the beginning of the experiment, they ask me if you have a survey, like what food I like? And so it's just like copy paste that to me again.''} (P32378; Body) \\

\addlinespace[2pt]
\specialrule{0.7pt}{1pt}{0pt}
\multicolumn{3}{@{}l}{\textbf{\textsc{Perceived Impact of AI Support}}} \\
\cmidrule(lr){1-3}
\addlinespace[1pt]

\hspace{0.7em}Influential episode
& \textbf{18 (11; 7)}
& \textit{``the main one, um, that I was like, yes, this, you know, this makes sense, and I'm actually gonna, um, carry out with its suggestion was that I was, like, gonna go play a sport later, and, you know, don't eat, um, whatever, like, heavy, salty foods.''} (P82247; Body) \\

\hspace{0.7em}Relevant but not useful
& \textbf{7 (3; 4)}
& P24624: ``it reminded me that I should buy chicken sausage \ldots{} I was like, well, I only have chicken sausage. That's all that's available. So it's like, Not helpful. Like, I have one choice.'' \\

\hspace{0.7em}Useful but not influential
& \textbf{8 (4; 4)}
& P54243: ``I think that is useful knowledge \ldots{} but then I just feel bad about food waste, so I would be like, okay, no, I'll still do it.'' \\

\hspace{0.7em}Influence without changing meal choice
& \textbf{7 (5; 2)}
& \textit{``the app reminded me to watch how the portion because last time I ate that and then I feel it's very oily. So it actually affected the final filling. It did not change the way, that did not change the dish. I choose to cook, but it did make me adjust the portion at probably like, how to make it less oily overall.''} (P35832; Body) \\

\hspace{0.7em}Ratings felt overlapping or confusing
& \textbf{7 (3; 4)}
& \textit{``sometimes, I would value the meal to be, something convenient over the taste. And, the AI could provide me things that, my previous meals, and I could see my previous comments, oh, this was cheap, or this was, nutritious, and, I feel like, it was both relevant and useful.''} (P73925; Decision) \\

\bottomrule
\end{tabularx}%
\end{adjustbox}
\end{table*}

\textbf{Despite higher ratings for Prospective support, participants expressed varied preferences for Support Orientation} (Table~\ref{tab:qual-orientation}). Fifteen participants (6 Body; 9 Decision) leaned toward \textsc{LookForward}, 13 (7 Body; 6 Decision) leaned toward \textsc{LookBack}, and five (3 Body; 2 Decision) expressed no clear preference. Notably, some reported using one orientation more frequently even while describing both orientations as similarly useful. For example, one mentioned that both orientations provided \textit{``pretty similar''} information, while they recalled using \textsc{LookForward} much more frequently because they enjoyed forecast feature (P65173; Body).

\textbf{Retrospective support was \textit{``useful''} when it brought back past experience not readily recalled} (11 Body; 7 Decision). A participant mentioned AI helped remind them of an ingredient they had used previously: \textit{``Say, you used a bit of honey last time, and I was like, yeah, that's a good reminder.''} (P33849; Decision). Seven participants (2 Body; 5 Decision) also described \textsc{LookBack} agents helped them notice connections across prior meals, such as repeated ingredient combinations or similar Body responses. However, seven participants (5 Body; 2 Decision) noticed \textbf{retrospective support to be limited when there was not yet enough relevant history for new kinds of meals.}

\textbf{Participants valued \textsc{LookForward} agents for providing actionable meal modification suggestions rather than entirely new options.} Twenty-two participants (13 Body; 9 Decision)
described meal modifications to adjust portions,
add or substitute ingredients, change preparation or timing, or otherwise
modifying an existing meal were helpful. One participant recalled AI suggestion to make their meal more filling: \textit{``AI suggested me to make some rice to go along with my veggies, so it's more filling because of what I mentioned, something in the past.''} (P45604; Decision). Eleven participants (9 Body; 2 Decision) described the forecasts from AI as useful for anticipating likely outcomes, and six (3 Body; 3 Decision) described agents introducing new meals or actions they had not already considered. At the same time, participants mentioned that the \textbf{Prospective support was less useful when participants had little room for change.} Twelve participants (5 Body; 7 Decision) described situations in which what they would eat was already constrained by available ingredients, family decisions, leftovers, or a meal that had effectively already been chosen in mind. \textcolor{black}{Even after choosing a dish, however, some participants found \textsc{LookForward} still useful as they could adjust the portion or how they prepared it.}

Participants' accounts also clarified how they interpreted the \textit{Relevance}, \textit{Usefulness}, and \textit{Influence} of AI support. Participants recalled episodes where relevant information was not necessarily useful for their decision, and useful information did not necessarily influence their actions. However, seven participants (3 Body; 4 Decision) gave episodes where support was relevant but not useful, while eight (4 Body; 4 Decision) mentioned support that was useful but not influential. Seven participants (5 Body; 2 Decision) described AI as influencing how they thought about or modified a meal without changing the meal choice itself. Overall, the perceived usefulness of Prospective support depended on room for modifying choices, whereas Retrospective support depended on the availability of relevant personal history.

\begin{table*}[tp]
\centering
\caption{What role participants wanted AI to play in supporting food-related decisions. $N$ indicates unique participants; values in parentheses are Body; Decision. Findings are non-mutually exclusive.}
\label{tab:qual-ai-role}
\footnotesize
\setlength{\tabcolsep}{4pt}
\renewcommand{\arraystretch}{1.06}

\begin{adjustbox}{max totalsize={\linewidth}{0.84\textheight}}%
\begin{tabularx}{\textwidth}{
@{}
>{\raggedright\arraybackslash}p{0.20\textwidth}
>{\raggedright\arraybackslash}p{0.12\textwidth}
X
@{}}
\toprule
\textbf{Themes}
& \textbf{$N$}
& \textbf{Representative quote} \\
\midrule

\multicolumn{3}{@{}l}{\textbf{\textsc{Desired Role of AI}}} \\
\cmidrule(lr){1-3}
\addlinespace[1pt]

\hspace{0.7em} Active Suggestion or Novel Information
& \textbf{27 (14; 13)}
& \textit{``Like if you had an AI as a coach, right? You don't need to ask the coach permission to eat a cheeseburger, but the coach, over time, can say, you've been eating too many cheeseburgers. Slow down.''} (P94757; Decision) \\

\hspace{0.7em} Preserve User Agency
& \textbf{15 (8; 7)}
& \textit{``sometimes if you like, pizza and like pasta or something and I want pasta, but I don't know. I just feel like pizza is tempting, so I just ask it, and maybe pizza, but still choose pasta anyway.''} (P32378; Body) \\

\hspace{0.7em} Reduce Cognitive Load
& \textbf{7 (3; 4)}
& \textit{``when you get back home from work or get back home from classes, having to think, oh, what do I have in my fridge versus if the agent already spits out a few recipes that they know your habits and they know what you like to eat, then it tremendously cuts down on the activation energy of making the meal.''} (P40578; Decision) \\

\hspace{0.7em} Compare Choices
& \textbf{6 (4; 2)}
& \textit{``it would just give me option 2, variant A, B, and C. And I'd be like, well, that's not really helpful because if I'm considering 4 options, I want to hear, pros and cons of each option, right?''} (P41332; Body) \\

\addlinespace[2pt]
\specialrule{0.7pt}{1pt}{0pt}
\multicolumn{3}{@{}l}{\textbf{\textsc{Concerns About AI Support}}} \\
\cmidrule(lr){1-3}
\addlinespace[1pt]

\hspace{0.7em} Hallucination / Trust
& \textbf{8 (4; 4)}
& \textit{``I would hope that it would be able to pull from, nutrition research, just to make sure that it wasn't giving suggestions that, were trained into it based off of, popular, but unhealthy food advice \ldots{} So it didn't accidentally give me a suggestion that was gonna steer me into orthorexia.''} (P84937; Decision) \\

\hspace{0.7em}Privacy / Discomfort
& \textbf{4 (3; 1)}
& \textit{``giving them their whole calendar is like, 0 boy, they can know everything I'm doing just for like figuring out my food.''} (P70417; Body) \\

\bottomrule
\end{tabularx}%
\end{adjustbox}
\end{table*}

\textbf{Participants Wanted AI to Suggest and Explain, While Leaving the Final Choice to Them.} Twenty-seven participants (14 Body; 13 Decision) described AI's role as suggesting or supporting their decision rather than making a decision \textit{on their behalf} (Table~\ref{tab:qual-ai-role}). One participant noted: \textit{``I would prefer that it not make decisions about which option was the best option \ldots{} that's my job. I wanna do that part.''} (P89132; \textcolor{black}{Decision}). Fifteen participants (8 Body; 7 Decision) specifically emphasized preserving their own final judgment. One participant, in contrast, was comfortable allowing AI to use personal information but said: \textit{``just don't make any decision for me.''} (P35832; Body).

\textbf{However, this preference for user agency did not mean that participants always wanted AI to remain passive.} Seven participants (3 Body; 4 Decision) wanted support that was somewhat more proactive or easier to access. One participant imagined support that reduced the effort of deciding what to cook after returning home: \textit{``when you get back home from work, having to think, oh, what do I have in my fridge versus if the agent already spits out a few recipes that they know your habits and they know what you like to eat, then it tremendously cuts down on the activation energy of making the meal.''} (P40578; Decision). Six participants (4 Body; 2 Decision) wanted the AI to surface alternatives or explain why one option might fit better than another. For example,\textit{``it would just give me option 2, variant A, B, and C. And I'd be like, well, that's not really helpful because if I'm considering 4 options, I want to hear the pros and cons of each option, right?''} (P41332; Body). Participants also expressed concerns about relying on AI support. Eight participants (4 Body; 4 Decision) raised concerns about inaccurate or hallucinated information, particularly when advice involved health or nutrition. Four (3 Body; 1 Decision) raised privacy concerns about the amount of personal information that more individualized support could require  (Table~\ref{tab:qual-ai-role}).

\begin{table*}[tp]
\centering
\caption{Prior technology experience, perceived differences from prior tools, limitations of current AI support, and requested directions for future FoodBody support. Counts indicate unique participants; qualitative findings are non-mutually exclusive.}
\label{tab:qual-prior-future}
\footnotesize
\setlength{\tabcolsep}{5pt}
\renewcommand{\arraystretch}{1.05}

\begin{adjustbox}{max totalsize={\linewidth}{0.84\textheight}}%
\begin{tabularx}{\textwidth}{@{}p{0.23\textwidth}X@{}}
\toprule
\textbf{Theme} & \textbf{Qualitative findings} \\
\midrule

\textbf{Prior App Experience}
& Conversational AI ($N=30/33$); Food / health tracking apps ($N=16/33$) \\

\midrule

\textbf{How FoodBody differed}
& Subjective experience and reflection beyond nutrient / metric tracking ($N=9$); 
Personal-history-grounded support ($N=5$); 
Specialized and structured meal support ($N=5$) \\

\midrule

\textbf{Current limitations}
& Generic, repetitive, or insufficiently personalized AI support ($N=9$); 
Information-dense or overly long responses ($N=9$); 
AI response latency ($N=5$); 
Interaction burden ($N=2$) \\

\midrule

\textbf{Requested future support}
& Goal-Aware Personalization ($N=20$); 
Meal Prep / Recipe Support ($N=20$); 
Longitudinal Trend and Insight Support ($N=17$); 
Activity / Body-Context-Aware Support ($N=11$); 
Ingredient / Pantry-Aware Support ($N=10$); 
Lifestyle / Cultural-Context-Aware Support ($N=8$); 
Cost-Aware Support ($N=4$); 
Social-Context-Aware Support ($N=2$) \\

\bottomrule
\end{tabularx}%
\end{adjustbox}
\end{table*}
\subsubsection{FoodBody Supported More Reflection and Insights Compared to Prior Tools, but Participants Wanted More Contextualized and Lower-Effort Support}

Participants distinguished FoodBody from prior tools through its focus on \textbf{subjective experience, prediction--experience reflection, and personal-history-grounded support} (Table~\ref{tab:qual-prior-future}). Nine participants (5 Body; 4 Decision) contrasted FoodBody with prior tools centered on calories, macronutrients, or other tracked quantities. One participant noted that FoodBody \textit{``asks you how you feel before and after,''} which they felt \textit{``not many apps really do''} (P73925; Decision). \textbf{Participants highlighted the practice of forming expectations before eating and comparing them with subsequent experiences, rather than simply logging meals.} Five participants (2 Body; 3 Decision) valued support grounded in their own meal history rather than generic advice, and five (3 Body; 2 Decision) highlighted FoodBody as a more specialized or structured tool for food-related reflection. Participants nevertheless identified limitations in the current AI support. Nine participants (4 Body; 5 Decision) described responses as generic, repetitive, or insufficiently informed by context, and nine (6 Body; 3 Decision) wanted shorter, less information-dense responses during meal decisions. Five (3 Body; 2 Decision) also described response latency as disruptive. For improvement, participants requested lower-effort support with more brief, open-ended questions. Goal-aware personalization and recipe or meal-prep support were suggested by 20 participants, while 17 (11 Body; 6 Decision) wanted longer-term trends across their accumulated meals. Participants also wanted the system to incorporate external recording of activity or bodily-state context ($N=11$), available ingredients or pantry inventory ($N=10$), and lifestyle or cultural context ($N=8$). Overall, participants wanted FoodBody to preserve its core \textit{prediction--experience--reflection} practice \textcolor{black}{while drawing on broader health context for personalization and reducing reflection effort without compromising its value}.

\newpage
\section{Discussion}
\label{sec:discussion}
\textcolor{black}{Through FoodBody, we investigated how personalized AI can support people's ability to form and refine their own expectations through everyday eating experiences.} Changes in self-prediction varied across outcome dimensions (RQ1), broader changes were more evident in food-related attention than in generalized self-regulation or body awareness (RQ2), and the perceived usefulness of AI support depended on the availability of relevant personal history and the actionability of the current decision (RQ3). We discuss what these findings suggest for designing personalized AI that supports human reasoning and learning from experience rather than optimizing predictions or recommendations alone.

\subsection{Self-Prediction and Experienced Outcomes} \label{sec:discussion-self-prediction}

\textcolor{black}{Our three-week field study provides initial evidence that human self-prediction is a promising design and evaluation target for personalized systems (RQ1).} Both Food--Body Prediction Error (FBPE) and Decision-Satisfaction Prediction Error (DSPE) were significantly lower at W2 and W3 relative to baseline (Table~\ref{tab:rq1-prediction}). Within Body prediction, changes were outcome-specific: \textbf{digestive-comfort prediction error was significantly lower at both W2 and W3}, positive-mood error only at W2, and energy/alertness error only at W3, whereas neither baseline contrast was significant for fullness or negative-mood error after Holm correction.

The qualitative findings further illustrated how participants learned about specific Body responses. Participants described becoming more attentive over time to particular Body responses (e.g.,\textit{digestive comfort, fullness,} and \textit{energy/alertness}), and to factors that could explain them (e.g., portion size, ingredients, eating speed, timing, and social context) (\S\ref{sec:qual-results}; Table~\ref{tab:qual-body-dimensions}). Prediction--experience discrepancies were also often described as useful when they drew attention to factors that had not initially been considered. For example, one participant noted, \textit{``I didn't realize this before, but I was like consistently \textbf{less full} than I thought I'd be for some things. So I would end up snacking more, and usually that was less healthy.''} (P91332; Body). Others connected discrepancies to factors outside the food itself, such as activity or timing. Another participant, for example, recalled that \textit{``there are several times where I eat too late for the dinner \dots and it affected my digestive feeling.''} (P35832; Body). These accounts do not establish what caused the reduction in prediction error, but they provide a similar picture of learning and reflection being organized around recurring relationships and greater awareness of discrepancies in specific FBPE outcome dimensions, rather than a uniform improvement across all dimensions. Consistent with prior work on learning from inaccurate predictions~\cite{MeyvisRatnerLevav2010}, these accounts illustrate how revisiting prediction discrepancies in everyday decisions can help people reconsider previously overlooked contextual factors.

Notably, changes in prediction accuracy were distinct from changes in experienced outcomes. \textbf{Despite the significant reduction in FBPE in the Body condition, changes in the five experienced Body outcomes did not differ significantly between conditions} (Table~\ref{tab:rq1-experienced}), while this lack of a between-condition shift is not necessarily surprising for subjective outcomes such as \textit{fullness} or \textit{energy/alertness}, which do not have a uniformly preferable direction across people or meals, and may vary across participants. Participants could therefore become more accurate at anticipating their own responses without the Body condition systematically shifting those responses in one direction. \textbf{Conversely, experienced decision satisfaction increased significantly more in the Decision condition at both W2 and W3 relative to W1 baseline}. During the interview, Decision participants also described becoming more deliberate about their choices; for example, one participant noted, \textit{``I guess I never really thought about my meal options to the extent that I did with the app.''} (P33849; Decision). One possibility is that repeatedly predicting and reflecting on decision satisfaction may have increased participants' attention to the decision itself, rather than only supporting their ability to forecast satisfaction. More broadly, this raises the possibility that asking users to repeatedly predict an outcome may also shape how they attend to and evaluate that outcome. Becoming more accurate at anticipating an outcome was empirically distinct from changing the outcome itself. This distinction matters for personalized AI because a system may help a person become better calibrated to their own responses without requiring those responses to move toward an externally defined target. 

\subsection{Body--Food Choice Congruence Increased} \label{sec:discussion-self-regulation}

\textbf{Body--Food Choice Congruence (BFCC) significantly increased from T0 to T3 across participants,} indicating greater self-reported alignment between food choices and bodily needs over the study period. \textbf{Eating self-regulation (SREBQ)increased significantly from T1 to T2, spanning the AI-supported week, but this increase was not significant pre-to-post study as well as MAIA-2 Body Listening nor Trusting} (Table~\ref{tab:rq3-focal}). \textcolor{black}{Together, these findings suggest that greater perceived alignment between food choices and bodily needs can emerge without corresponding significant changes in broader eating self-regulation or interoceptive awareness (RQ2).}

Our qualitative findings provided multiple accounts of changes that were less clearly reflected in these broader measures. Across both Outcome Focus groups, participants described becoming more intentional or attentive around eating ($N=25$), recognizing patterns in their food choices ($N=23$) and Body outcomes ($N=17$), and recognizing external or contextual influences on their eating ($N=14$). Explicit habit or action change was mentioned less often ($N=4$; Table~\ref{tab:qual-learning}). For example, one participant reported that logging \textit{``makes me eat impulsively less. I would say, because I'm being more considerate,''} (P78391; Decision), describing behavioral change. Across the quantitative and qualitative findings however, changes were more consistently reflected in participants' attention to eating, recognition of recurring patterns, and consideration of contextual factors than in broader self-regulatory or behavioral measures. \textcolor{black}{Learning to anticipate one's experiences and developing broader self-regulatory capabilities may therefore follow different trajectories, a distinction worth considering when applying cyclical models of self-regulation~\cite{Zimmerman2002SelfRegulatedLearner}.} 

\subsection{Retrospective and Prospective Support Served Different Decision Needs} \label{sec:discussion-ai-support}

\textcolor{black}{While the prediction--experience--reflection workflow enables people to generate and examine personal evidence independently of AI, personalized AI offers opportunities to bring that evidence into subsequent decisions. Complementing prior work on reflection-to-action~\cite{Kim2026BreakingNegativeCycles}, participants' accounts illustrate how AI can resurface overlooked experiences and introduce alternatives that people may not independently consider (RQ3).} \textcolor{black}{Among participants who rated both orientations, the Prospective cards received higher ratings for relevance, usefulness, and
influence (Figure~\ref{fig:rq2-ratings}). Interview preferences were divided: 15 participants favored Prospective support, 13 favored Retrospective support,
and five expressed no clear preference (Table~\ref{tab:qual-orientation}).} Qualitative interviews further surfaced why and under what scenarios these types of support were helpful. Participants mentioned \textsc{LookBack} was most useful when personal history contained a relevant experience worth resurfacing ($N=18$) or helped reveal a recurring pattern ($N=7$), and less useful when relevant history was still sparse ($N=7$) or already familiar. \textsc{LookForward}, in comparison, was most useful while participants could still act on the support, commonly through changes to portions, ingredients, or preparation ($N=22$), and less useful when there was little room to modify the decision or when it had already been made ($N=12$). \textcolor{black}{These findings suggest that the value of personalized AI support depends on both \emph{informativeness of personal history} and \emph{actionability of the current decision}. Support may be most valuable when it surfaces information beyond what users already recognize and offers opportunities to act on it.} Participants' accounts also revealed distinctions between the perceived relevance, usefulness, and influence of AI support, including episodes where support was \textit{relevant but not useful} ($N=7$) or \textit{useful but not influential} ($N=8$). Influence did not necessarily require changing the meal choice itself: some participants instead adjusted aspects of an existing choice, while other information remained relevant or useful without ultimately influencing the decision (\S\ref{sec:qual-results}). 

\section{Limitations and Future Work}
\label{sec:limitations}

\paragraph{Study Design and Causality.} \textcolor{black}{Current study does not establish the causal effects of AI support because its contribution cannot be disentangled from continued prediction--experience--reflection practice or other time-varying factors across the baseline, AI-supported, and post-AI phases (\S\ref{sec:study-design}). We randomized Outcome Focus rather than AI availability to study human self-prediction with FoodBody usage as a whole. Accordingly, RQ2 examined when and how people sought and perceived different forms of personalized AI support, rather than their causal effectiveness. Future studies could isolate the contribution of AI support beyond repeated practice by randomizing AI availability and including a control group that follows the same workflow without AI support. Given limited empirical evidence to guide such study designs, we first examined whether human self-prediction could measurably improve within three weeks, which broader self-regulatory measures changed, and whether Outcome Focus shaped longitudinal changes and engagement with AI support. The current study aimed to inform the design of controlled interventions that evaluate specific AI support mechanisms without presupposing their validity or effectiveness.}

\paragraph{Evaluating and Designing AI Support.} \textcolor{black}{To understand how participants perceived individual AI support cards, we used} \textit{Relevance}, \textit{Usefulness}, and \textit{Influence} ratings, which were study-specific rather than previously validated measures. \textcolor{black}{As participants chose which Support Orientation to request, rating differences may also reflect variation in decision contexts and support needs.} Building on the distinctions observed between these constructs (\S\ref{sec:discussion-ai-support}), future work could further validate them and examine additional dimensions such as feasibility.\textcolor{black}{Beyond participants' perceptions, the accuracy and contextual appropriateness of AI-generated support could require separate evaluation. We used an off-the-shelf language model to explore the affordances and limitations of personalized AI in everyday decision-making, without assuming that AI could predict people's outcomes more accurately than they could themselves. Future work focusing on AI capabilities could examine how personal agents can efficiently retrieve and consolidate experiences across time, reason over potentially conflicting outcomes, and adapt to users' evolving preferences and circumstances (Table~\ref{tab:qual-prior-future}). While we descriptively compared selected AI forecasts with subsequent \textit{experienced} outcomes (Appendix~\ref{app:lookforward-forecast-check}), future studies could systematically evaluate forecast accuracy and the predictive contribution of personal history by comparing forecasts from the same model with and without access to that history while holding the current context constant. Additionally, evaluation can also examine how AI support enters human deliberation. Our prediction-error analyses assessed finalized predictions, which could incorporate AI-generated information in Week~2 (\S\ref{sec:measures-RQ1}). We examined post-AI prediction revisions and option switches descriptively (Appendix Table~\ref{tab:participant-post-ai-actions}), as revisions may reflect both independent deliberation and AI support, and option switches may involve predictions for different meals. Future work could estimate how AI causally affects prediction revisions and choice modifications during deliberation and how these relate changes to subsequent prediction accuracy.}

\paragraph{Extending Self-Prediction Practice.}
\textcolor{black}{Future HCI and clinical studies examining postprandial experiences or eating-related self-regulatory behaviors could explore variations of the current prediction--experience--reflection practice. For example, the two Outcome Focus conditions involved unequal prediction and reflection tasks (\S\ref{sec:measures-outcomes}). Although we analyzed self-prediction accuracy within each condition (\S\ref{sec:data-analysis}), this asymmetry may influence the allocation of attention and depth of reflection. While we detected no significant between-condition differences in AI engagement, future designs could match task burdens, support joint prediction of Body and Decision outcomes, or dynamically adapt retrospective and prospective support during decision-making.} Additionally, longer studies may better capture the diversity of participants’ everyday eating experiences and longer-term changes in self-regulation. \textcolor{black}{As FoodBody focuses on self-prediction practice rather than comprehensive food tracking, accumulated personal histories do not necessarily capture all eating experiences, and portion information was limited to optional descriptions and the percentage consumed rather than standardized quantities. Building on the importance of history informativeness and decision actionability (\S\ref{sec:discussion-ai-support}), longer deployments with richer contextual information could examine how the usefulness of personalized AI varies across meal contexts and as personal histories accumulate. Such deployments could also examine whether improvements in self-prediction and food-specific attention persist or are accompanied by broader behavioral changes and eating outcomes (\S\ref{sec:discussion-self-regulation}).}

\section{Conclusion}
\label{sec:conclusion}

This study investigated human self-prediction as an explicit design and evaluation target for personalized AI in everyday decisions involving subjective, multidimensional, and context-dependent outcomes. In a three-week mixed-methods field study ($N=34$; 1,011 logged meals), participants used \textbf{FoodBody} to practice repeated prediction--experience--reflection while accumulating personal histories for subsequent AI support. 

Self-prediction accuracy improved significantly within each Outcome Focus condition during the AI-supported (W2) and post-AI (W3) weeks relative to baseline (W1). Experienced decision satisfaction increased more under Decision focus, whereas changes in experienced Body outcomes did not differ significantly between conditions, illustrating that becoming more accurate at anticipating an outcome is empirically distinct from changing the outcome itself (RQ1). Body--Food Choice Congruence increased from pre- to post-study, and eating self-regulation increased from W1 to W2, although eating self-regulation and body awareness showed no significant pre-to-post changes. Participants more commonly reported increased attention to and recognition of personal eating patterns than explicit behavioral changes (\textcolor{black}{RQ2}). Participants' use of and perceptions of \textcolor{black}{on-demand} AI support further revealed that its usefulness depended on what users could learn from past experiences and what they could act upon in current decisions (\textcolor{black}{RQ3}).

\textcolor{black}{To our knowledge, this is the first longitudinal field study to investigate \textit{multidimensional human self-prediction} as a target for \textit{personalized AI} in everyday eating decisions (\S\ref{sec:related-work}). By varying Outcome Focus (Body vs.\ Decision) and examining Retrospective and Prospective support, the study offers empirical insight into \textit{which outcomes to target} and \textit{how to support human self-prediction}. These can inform future controlled studies designed to isolate the contribution of AI support from repeated self-prediction practice (\S\ref{sec:limitations}).} More broadly, this work \textcolor{black}{reimagines personal AI agents beyond replacement or momentary augmentation by bringing the experiences and judgments of people's \textit{past selves} into \textit{current decisions}, potentially supporting more capable \textit{future selves}.}

\bibliographystyle{ACM-Reference-Format}
\bibliography{references}

\clearpage
\appendix
\section{Agent Prompts and Implementation Details}
\label{app:agent-implementation}

The four FoodBody agent configurations described in Table~\ref{tab:agent-design} used \texttt{gpt-5.6-sol} with medium reasoning effort, a 32,000-token output budget, a 90-second timeout, one retry, and response storage disabled. All calls returned outputs following structured schema.

\paragraph{Shared Inputs and Constraints.} All agents received the current leading option and available meal context, including meal time, dining mode, priorities, ingredients or restaurant menu, and optional meal-specific notes. \textcolor{black}{As FoodBody focuses on self-prediction rather than comprehensive food tracking, meals without prior predictions cannot be logged retrospectively. Participants were instructed that they could describe such meals or snacks in optional notes during subsequent meal decisions. The app did not collect planned serving sizes in a dedicated field, but participants could describe intended portions in these notes. After eating, participants reported the percentage of the meal consumed, which could be retrieved for subsequent AI support. This percentage represents the fraction consumed rather than the absolute amount.} Agents also received available personal profile information,
as illustrated below.
Up to 16 recent user-originated session events, such as option changes, prediction updates, ratings, flags, and meal-specific constraints, could also be included. Historical outcomes and reflections were separated by \emph{Outcome Focus}, as described in \S\ref{sec:agent-inputs} and Table~\ref{tab:agent-design}. When a restaurant-menu photo was provided, \textcolor{black}{a separate vision call to \texttt{gpt-5.6-sol} transcribed visible menu items. The resulting text was appended to the Prospective agents' prompts to constrain which dishes they could suggest.}

\begin{table*}[t]
\centering
\small
\setlength{\tabcolsep}{0pt}

\begin{minipage}[t]{0.485\textwidth}
\vspace{0pt}
\begin{promptbox}{Shared Personal Profile}
- dietary restrictions: {DIETARY_RESTRICTIONS}\\
- allergies: {ALLERGIES}\\
- food/cuisine preferences: {PREFERENCES}\\
- flavor preferences: {FLAVOR_PREFERENCES}\\
- dislikes: {DISLIKES}\\
- self-reported food--body patterns: {FOOD_BODY_PATTERNS}
\end{promptbox}
\end{minipage}
\hfill
\begin{minipage}[t]{0.485\textwidth}
\vspace{0pt}
\begin{promptbox}{Shared Prospective Constraints}
Treat allergies, dietary restrictions, and meal-specific constraints as
hard constraints and avoid disliked foods.

When a restaurant menu is available, use only listed items or
modifications to the current choice.

Use only supplied personal history and context; do not invent
experiences, outcomes, ratings, or quotations.
\end{promptbox}
\end{minipage}

\end{table*}

\paragraph{Agent Instructions.} Retrospective agents retrieved up to five experiences, ranked them by relevance and usefulness, and classified evidence as supporting, against, mixed, or neutral context; returning no relevant evidence was valid. Prospective agents generated up to three actions and were instructed not to favor changing the current choice when keeping it was expected to fit equally well or better. Retrospective outputs contained the selected experience, relevance, evidence direction, and summary, plus relevant Body dimensions (\textsc{Remind}) or a decision pattern (\textsc{Review}). Prospective outputs contained the action, cited evidence, rationale, evidence strength, and confidence, plus five predicted Body outcomes (\textsc{Forecast}) or predicted decision satisfaction (\textsc{Rethink}).

\begin{table*}[t]
\centering
\footnotesize
\setlength{\tabcolsep}{0pt}

\begin{minipage}[t]{0.485\textwidth}
\vspace{0pt}
\begin{promptbox}{\textsc{Remind}: Retrospective Body}
Retrieve prior meals that may help anticipate how the current choice
could affect fullness, digestive comfort, energy, positive mood, or
negative mood.

Consider meal characteristics, portion, context, actual Body outcomes,
and reflections on factors contributing to prediction--experience
discrepancies. Do not retrieve meals merely because names or ratings
are similar.

Ground claims in supplied records and preserve participant quotations
verbatim.
\end{promptbox}
\end{minipage}
\hfill
\begin{minipage}[t]{0.485\textwidth}
\vspace{0pt}
\begin{promptbox}{\textsc{Review}: Retrospective Decision}
Retrieve prior eating decisions that may help evaluate the current
decision.

Consider prior options and tradeoffs, goals or constraints, decision
satisfaction, would-choose-again responses, and reflections on what
went well or what the participant would change next time. Do not
retrieve decisions merely because the meals are similar.

Ground claims in supplied records and preserve participant quotations
verbatim.
\end{promptbox}
\end{minipage}

\vspace{5pt}

\begin{minipage}[t]{0.485\textwidth}
\vspace{0pt}
\begin{promptbox}{\textsc{Forecast}: Prospective Body}
Using the current context and retrieved Body evidence, generate up to
three practical actions.

For each action, forecast fullness, digestive comfort, energy,
positive mood, and negative mood on the 1--7 scales. Compare actions
using relevant personal evidence and current priorities, including
prediction-gap reflections when informative.

Do not favor change when the current option is expected to fit as well
or better. Explain forecasts using the strongest personal evidence and
remain uncertainty-aware.
\end{promptbox}
\end{minipage}
\hfill
\begin{minipage}[t]{0.485\textwidth}
\vspace{0pt}
\begin{promptbox}{\textsc{Rethink}: Prospective Decision}
Using the current context and retrieved Decision evidence, generate up
to three practical actions.

For each action, forecast decision satisfaction on the 1--7 scale.
Compare actions using prior outcomes, tradeoffs, reflections, and
current priorities or constraints, including prediction-gap
reflections when informative.

Do not favor change when the current option is expected to be equally
or more satisfying. Explain forecasts using the strongest personal
evidence and remain uncertainty-aware.
\end{promptbox}
\end{minipage}

\end{table*}

\paragraph{Validation and Agent Ordering.} Application-side validation removed duplicate or unknown meal identifiers, verified quotations against participant-authored records, and displayed at most three validated Retrospective cards or Prospective suggestions. If Retrospective support was invoked first, its validated evidence was passed to the corresponding Prospective agent; if Prospective support was invoked first, the corresponding retrieval ran internally. Generation could proceed without sufficiently relevant personal evidence, but evidence strength and confidence were then set to \texttt{thin} and \texttt{low}; failed calls instead produced an unavailable state. Dietary and menu constraints were prompt-based rather than guaranteed post-generation filters. During W1 and W3, when agents were unavailable, participants still completed the same prediction--experience--reflection workflow without AI support.

\clearpage
\section{Additional Study Materials and Results}
\label{app:additional-materials}
\begin{figure*}[t]
    \centering
\includegraphics[width=0.92\textwidth]{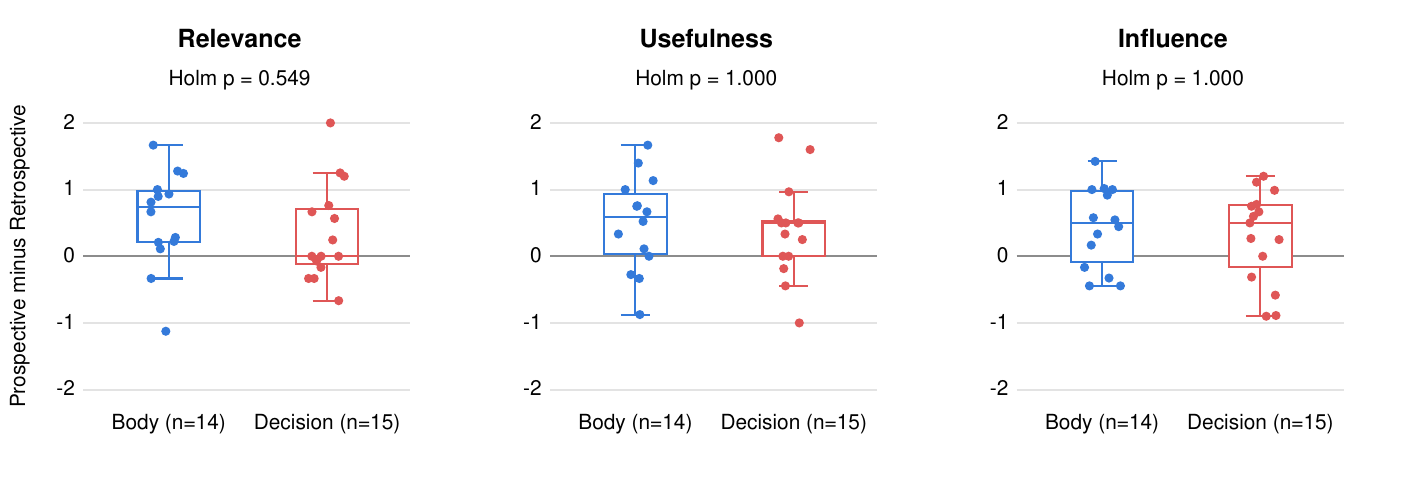}
    \caption{Exploratory Prospective-minus-Retrospective differences in Relevance, Usefulness, and Influence by Outcome Focus. None of the Body-versus-Decision comparisons was significant before or after Holm correction.}
    \label{fig:app-rq2-condition}
\end{figure*}

\begin{figure*}[t]
\centering
\includegraphics[width=0.95\textwidth]
  {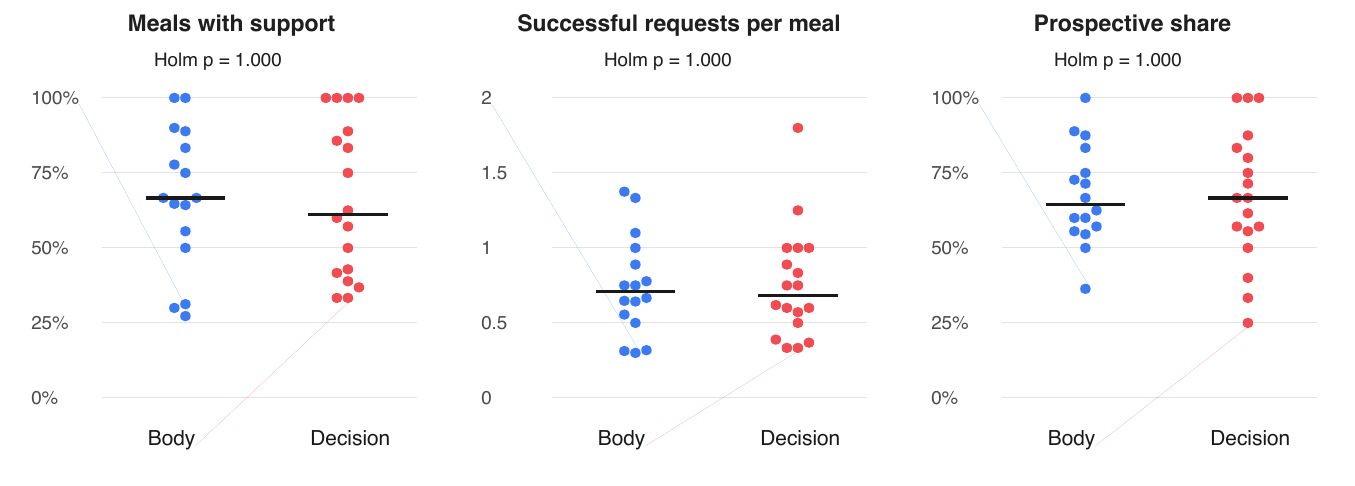}
\caption{\textcolor{black}{Week~2 AI engagement among all 34 participants.
Each point represents one participant, and horizontal bars show
condition medians. From left to right, the panels show the percentage
of logged meals with at least one successful request, the number of
successful requests per logged meal, and the percentage of successful
requests that were Prospective. A successful request returned at least
one support card.}}
\label{fig:app-rq2-engagement}
\end{figure*}

This section provides supplementary study materials and analyses, including participant flow and meal-level analysis samples (Tables~\ref{tab:participant-flow} and~\ref{tab:meal-analysis-samples}), the semi-structured exit interview guide (Table~\ref{tab:interview_questions}), and additional qualitative examples (Table~\ref{tab:qual-body-dimensions}). Supplementary quantitative results include self-regulatory measures and scale reliability (RQ2; Tables~\ref{tab:app-rq3-ies2} and~\ref{tab:app-rq3-reliability}), and AI engagement and support evaluation (RQ3; Tables~\ref{tab:w2-ai-engagement-counts}, \ref{tab:app-rq2-engagement}, and~\ref{tab:app-rq2-flag-sensitivity}; Figures~\ref{fig:app-rq2-engagement} and~\ref{fig:app-rq2-condition}).

\subsection{\textcolor{black}{Participant Flow and Meal-Level Analysis Samples}}
\label{app:analysis-samples}

\begin{table}[t]
\centering
\caption{\textcolor{black}{Participant counts by study stage and analysis. Each row counts unique participants.}}
\label{tab:participant-flow}
\small
\begingroup
\color{black}
\begin{tabular}{@{}lrrr@{}}
\toprule
Study stage or analysis & Body & Decision & Total \\
\midrule
Randomized                                 & 18 & 18 & 36 \\
Included in Week~2 meal analyses                   & 16 & 18 & 34 \\
Included in Week~3 meal analyses                   & 16 & 16 & 32 \\
Included in prediction-error analyses & 16 & 18 & 34 \\
Participated in post-study interviews      & 16 & 17 & 33 \\
\bottomrule
\end{tabular}
\endgroup
\end{table}
\textcolor{black}{Table~\ref{tab:participant-flow} summarizes participant counts across study stages and analyses. Two Body participants withdrew during Week~1. Of the 18 Decision participants included in Week~2 analyses, one did not meet the Week~3 meal-logging criterion within the permitted study duration. For another, we excluded 20 Week~3 meal logs because of an app condition-implementation error. Eligible Week~1 and Week~2 observations from both participants were retained in the longitudinal analyses.} \textcolor{black}{Table~\ref{tab:meal-analysis-samples} summarizes retained meal logs and prediction-error observations by study week and assigned condition. Food--Body Prediction Error (FBPE) required paired pre-meal predictions and post-meal ratings for all five Body outcomes. Decision-Satisfaction Prediction Error (DSPE) required a paired pre-meal prediction and post-meal rating of decision satisfaction. Of the 1,011 retained meal logs, 951 met the inclusion criterion for the participant's assigned condition. Of the remaining 60, 46 had neither prediction-error measure available (16 Body, 30 Decision), and 14 had paired ratings only for the other condition's prediction target (4 Body, 10 Decision). Meals with an available post-meal rating could still contribute to the analysis of that experienced outcome.}

\begin{table}[t]
\centering
\caption{\textcolor{black}{Week~2 AI requests and meals with AI support
by assigned Outcome Focus.}}
\label{tab:w2-ai-engagement-counts}
\small
\begingroup
\color{black}
\begin{tabular}{@{}lrrr@{}}
\toprule
 & Body & Decision & Total \\
\midrule
\multicolumn{4}{@{}l}{\textit{Participants}} \\
With Week~2 meal logs                         & 16  & 18  & 34  \\
With at least one successful request          & 16  & 18  & 34  \\
Meeting the protocol threshold for attempts   & 16  & 14  & 30  \\
\midrule
\multicolumn{4}{@{}l}{\textit{Meals}} \\
Logged meals                                  & 197 & 174 & 371 \\
With at least one request attempt             & 119 & 107 & 226 \\
With at least one successful request          & 118 & 103 & 221 \\
\midrule
\multicolumn{4}{@{}l}{\textit{Requests}} \\
All request attempts                          & 135 & 126 & 261 \\
Successful Retrospective requests             & 41  & 42  & 83  \\
Successful Prospective requests               & 88  & 76  & 164 \\
Total successful requests                     & 129 & 118 & 247 \\
Unavailable requests                          & 6   & 8   & 14  \\
\bottomrule
\end{tabular}

\smallskip
\parbox{0.97\linewidth}{\footnotesize
\textit{Note.} The protocol threshold was at least five request attempts
across at least three distinct meals and three distinct meal dates.
A successful request returned at least one card. A meal counted once
as AI-supported if any request succeeded. Five meals had only
unavailable requests. Of the 14 unavailable requests, six had a
connection error, two timed out, five were rejected because the service
did not support the region, and one had no more specific failure reason.}
\endgroup
\end{table}

\textit{}\section{Qualitative Interview Materials}
\label{app:interview-questions}
\begin{table*}[t]
\centering
\small
\caption{Semi-structured exit interview questions.}
\label{tab:interview_questions}
\begin{tabular}{p{0.05\textwidth} p{0.89\textwidth}}
\toprule
\textbf{Q} & \textbf{Semi-Structured Interview Questions} \\
\midrule

\multicolumn{2}{l}{\textit{\textbf{Overall Experience and Use Context}}} \\

Q1 &
Thinking back to before the study, what motivated you to participate, and what did you expect FoodBody to be like? Was anything about the actual experience different, surprising, or unexpected? \\

Q2 &
Can you walk me through how you typically used FoodBody around a meal? Did your experience differ depending on the type of meal, time of day, where you were eating, or other circumstances? Were there situations where the app fit particularly well or was difficult to use? \\

\addlinespace
\multicolumn{2}{l}{\textit{\textbf{Experience with Prediction--Experience--Reflection Loop}}} \\

Q3 &
How did the process of logging before, during, and after a meal feel? Were any parts particularly challenging, easy, or enjoyable? \\

Q4 &
Thinking about the different questions and ratings you completed while logging, which felt useful or worth reflecting on, and which felt redundant, difficult to answer, or unnecessary? Were there any you would keep, change, or remove? \\

Q5 &
FoodBody asked you to predict how a meal would affect you, record how you actually felt afterward, and reflect on differences between the two. What was that process like for you? Did it affect what you noticed or thought about, if at all? Did your experience with it change over time? \\

\addlinespace
\multicolumn{2}{l}{\textit{\textbf{Experience with FoodBody AI Agents and Evaluation}}} \\

Q6 &
During the AI-supported week, you could use \textit{Look Back} to retrieve relevant past experiences or \textit{Look Forward} to explore alternatives and possible outcomes. How did these two features compare for you? Did you use or prefer one more than the other, if at all, and why? \\

Q7 &
The AI responses could be rated for relevance, usefulness, and influence. How did you interpret these ratings? What made you give a response higher or lower ratings on each of these dimensions? \\

Q8 &
Can you think of any AI responses that stood out to you? How, if at all, did they affect your thinking or what you decided to do? Were there cases where a response seemed relevant or useful but did not affect your decision? \\

Q9 &
If FoodBody continued learning from your meals and experiences over a longer period of time, what, if anything, would you want the AI to do for you? \\

Q10 &
Is there any additional information beyond what you entered directly that you would want FoodBody to use? Why or why not? \\

\addlinespace
\multicolumn{2}{l}{\textit{\textbf{Role of AI and Comparison with Other Tools}}} \\

Q11 &
Before joining this study, had you used conversational AI for food, health, or other personal decisions? If so, how did you use it, and what did you find helpful or limiting about that experience? \\

Q12 &
Have you used other food, health, exercise, or self-tracking apps? If so, what was your experience with them, and were there particular features you found useful or unhelpful? \\

Q13 &
How did FoodBody compare with other AI or tracking tools you have used (in Q11 and Q12)? Were there things that FoodBody did better or worse, and what, if anything, would needs to be improved? \\

Q14 &
In general, what role, if any, would you want AI to have in supporting eating or health decisions? How involved would you want it to be, and are there things you would not want AI to do on your behalf? What level of automation or proactivity would you be comfortable with from AI agents? \\

\addlinespace
\multicolumn{2}{l}{\textit{\textbf{Anything Learned and Future Use}}} \\

Q15 &
Over the three weeks, did you notice any changes in how you thought about yourself, your eating decisions, how your body responds to food, or your relationship with food? If so, what did you notice? \\

Q16 &
If FoodBody were available for everyday use without study compensation, would you want to continue using it? Why or why not? If you could simplify or customize it, what features, if any, would you keep or change? Who, if anyone, do you think might find an app like this useful? \\

Q17 &
Is there anything important about your experience that we have not talked about, or any final suggestions you would like to share? \\

\bottomrule
\end{tabular}
\end{table*}

\begin{table*}[t]
\centering
\caption{Examples of dimension-specific learning and prediction--experience
discrepancies described in post-study interviews. Participants could describe
more than one Body outcome or contributing factor. Quotes are shown separately
for the Body and Decision Outcome Focus conditions.}
\label{tab:qual-body-dimensions}
\small
\setlength{\tabcolsep}{4pt}
\renewcommand{\arraystretch}{1.06}

\begin{tabularx}{\textwidth}{
@{}
>{\raggedright\arraybackslash}p{0.20\textwidth}
>{\raggedright\arraybackslash}p{0.10\textwidth}
X
@{}}
\toprule
\textbf{Dimension / Pattern}
& \textbf{Participant}
& \textbf{Representative quote} \\
\midrule

\multicolumn{3}{@{}l}{\textbf{\textsc{Body Outcome Focus}}} \\
\cmidrule(lr){1-3}
\addlinespace[1pt]

Energy / alertness and digestive comfort
& P41332
& ``I think I have become more aware of like, what energizes me and what I like. Like, what's better for my digestion, through using this.'' \\

Energy / alertness
& P41332
& ``looking at it myself, I, I, I couldn't really pick out much other than like, carbs and oil make me tired. That's I think what I learned.'' \\

Energy / alertness
& P91332
& ``Like I, in reflecting, noticed pretty explicitly that, if I eat, a carb heavy lunch, for example, I feel a lot more tired. Like a couple hours later.'' \\

Fullness / repeated prediction discrepancy
& P91332
& ``there are some meals that I eat is kind of like go-to's because they're easy to make and relatively fast. That I end up feeling hungry after \ldots{} I was like consistently less full than I thought I would be for some things. So I would end up like snacking more.'' \\

Mood / contextual attribution
& P91332
& ``I think, even in the cases where my mood was boosted in the context of food, I noticed that it was, it more so felt like it was like the social interaction that I had at the meal than the meal itself.'' \\

Fullness / time-of-day pattern
& P65173
& ``And I noticed, just, over just, the days and the weeks that I tended to, want to eat more, around lunchtime, particularly, and was surprised by, how full I would get, or, how quickly full I would get around, dinner time \ldots{} Which I didn't recognize before this.'' \\

Fullness / ingredients and control
& P65173
& ``when I know exactly what ingredients there are, I have a better picture of, how full I'll be. The less ingredients there were or, the more control I had over whatever I was making.'' \\

Energy / prediction discrepancy
& P70417
& ``I guess I've kind of thought about like my caffeine intake a bit more. Of, mainly because I'd mess up my, prediction and then, post review and be like, oh, I'm a lot more awake now.'' \\

Mood / contextual attribution
& P33074
& ``the positive versus negative mood, it's definitely, I feel like, at least for me, it definitely influenced a lot more by, random other things that are kind of just going on in my workday versus, the food per se.'' \\

Digestive comfort / timing
& P35832
& ``it really depends on how much I wait because after 30 minutes, maybe I'm really full, but after one hour, the digestive comfort will be a higher score.'' \\

Mood / contextual attribution
& P35832
& ``And the mood is a little bit ambiguous because that's harder to define. There are so many things that affect the mood every day, like on a stressful day or on a like completely happy, relaxing day.'' \\

Fullness
& P56347
& ``I think there's just, there are certain times where it was, too full. I just like that helped.'' \\

Portion / Body response
& P53197
& ``So I think that part has maybe more conscious of like what the portions that I'm eating are. So I think that's something that I have learned.'' \\

\addlinespace[2pt]
\specialrule{0.7pt}{1pt}{0pt}
\multicolumn{3}{@{}l}{\textbf{\textsc{Decision Outcome Focus}}} \\
\cmidrule(lr){1-3}
\addlinespace[1pt]

Fullness and digestive comfort
& P44359
& ``I definitely learn more about the patterns between like, how full I ate, how, sorry, how full I felt, after eating something. Because I didn't really think about that before or like digestive comfort. That was something I hadn't really, ever considered.'' \\

Energy / alertness
& P73925
& ``now it's, I'm seeing patterns of, what foods make me feel more alert after versus what foods, kind of put me into a food coma after.'' \\

Body response / contributing factors
& P73925
& ``maybe it has to do with the portion size or like maybe it has to do with the ingredients I used or how fast I ate.'' \\

\bottomrule
\end{tabularx}
\end{table*}

\begin{table}[t]
\centering
\caption{\textcolor{black}{Week~2 AI engagement by assigned Outcome Focus.
Values are participant-level medians for Body ($n=16$) and Decision
($n=18$).}}
\label{tab:app-rq2-engagement}
\small
\begingroup
\color{black}
\begin{tabular}{@{}lrrrr@{}}
\toprule
Measure & Body & Decision & $U$ & $p_{\mathrm{Holm}}$ \\
\midrule
Meals with AI support (\%)        & 66.7 & 61.3 & 146.0 & 1.000 \\
Successful requests per meal      & .708 & .685 & 144.5 & 1.000 \\
Prospective share of successful
  requests (\%)                   & 64.6 & 66.7 & 143.5 & 1.000 \\
\bottomrule
\end{tabular}

\smallskip
\parbox{0.97\linewidth}{\footnotesize
\textit{Note.} For each participant, we divided the number of meals
with at least one successful request by the number of logged Week~2
meals. We used the same meal denominator for successful requests per
meal, counting each successful request separately. Prospective share
was the percentage of successful requests made with
\textsc{LookForward}. We compared conditions using two-sided
Mann--Whitney $U$ tests and applied Holm correction across the three
measures.}
\endgroup
\end{table}

\begin{table*}[t]
\centering
\caption{\textcolor{black}{Participants, retained meal logs, and meal-level prediction-error observations by study week and assigned condition. The all-weeks row counts each participant once and sums meals across weeks.}}
\label{tab:meal-analysis-samples}
\small
\begingroup
\color{black}
\begin{tabular}{@{}lrrrrrrrr@{}}
\toprule
& \multicolumn{3}{c}{Body}
& \multicolumn{3}{c}{Decision}
& \multicolumn{2}{c}{Total} \\
\cmidrule(lr){2-4}\cmidrule(lr){5-7}\cmidrule(l){8-9}
Study week & Participants & Meal logs & FBPE included & People & Meal logs & DSPE included & Meal logs & PE included\\
\midrule
Week~1    & 16 & 201 & 197 & 18 & 175 & 158 &   376 & 355 \\
Week~2    & 16 & 197 & 190 & 18 & 174 & 165 &   371 & 355 \\
Week~3    & 16 & 144 & 135 & 16 & 120 & 106 &   264 & 241 \\
\midrule
All weeks & 16 & 542 & 522 & 18 & 469 & 429 & 1,011 & 951 \\
\bottomrule
\end{tabular}
\endgroup
\end{table*}

\begin{table*}[t]
\centering
\caption{\textcolor{black}{Week~2 support ratings with and without flagged cards.
Both analyses included the same 29 paired participants and yielded the same
medians of participant-level mean ratings. The two $p$-value columns report
paired Wilcoxon signed-rank tests with Holm correction across the three ratings
within each analysis.}}
\label{tab:app-rq2-flag-sensitivity}
\small
{\color{black}
\begin{tabular}{@{}lrrrr@{}}
\toprule
& \multicolumn{2}{c}{Median rating}
& \multicolumn{2}{c}{Holm-adjusted $p$} \\
\cmidrule(lr){2-3}\cmidrule(l){4-5}
Rating & Retrospective & Prospective & Flags included & Flags excluded \\
\midrule
Relevance  & 3.83 & 4.13 & .007 & .008 \\
Usefulness & 3.50 & 3.86 & .006 & .005 \\
Influence  & 2.89 & 3.10 & .007 & .008 \\
\bottomrule
\end{tabular}
}
\end{table*}

\begin{table*}[t]
\centering
\caption{IES-2 pre-to-post tests. Body--Food Choice Congruence was the primary subscale. The overall IES-2 score and primary subscale were tested separately, with Holm correction applied across the three secondary subscales.}
\label{tab:app-rq3-ies2}
\small
\setlength{\tabcolsep}{3.6pt}
\begin{tabular}{@{}lrrr@{}}
\toprule
\textbf{Measure}
& \textbf{$\hat{\beta}$ [95\% CI]}
& \textbf{Raw $p$}
& \textbf{$p_{\mathrm{Holm}}$} \\
\midrule

\textbf{IES-2 Total}
& $.110\,[.009,.210]$
& $.032^{*}$
& --- \\


\quad Unconditional Permission to Eat
& $-.100\,[-.272,.071]$
& $.251$
& $.251$ \\

\quad Eating for Physical Rather than Emotional Reasons
& $.193\,[-.019,.405]$
& $.074$
& $.148$ \\

\quad Reliance on Hunger and Satiety Cues
& $.190\,[.006,.375]$
& $.043$
& $.130$ \\

\quad \textbf{Body--Food Choice Congruence (Primary)}
& $.147\,[.015,.279]$
& $.029^{*}$
& --- \\

\bottomrule
\end{tabular}

\end{table*}

\begin{table}[t]
\centering
\caption{Internal consistency of the focal RQ2 scales at their administered assessments. Values are Cronbach's $\alpha$.}
\label{tab:app-rq3-reliability}
\small
\begin{tabular}{@{}lrrrr@{}}
\toprule
\textbf{Scale} & \textbf{T0} & \textbf{T1} & \textbf{T2} & \textbf{T3} \\
\midrule
SREBQ & .721 & .583 & .566 & .746 \\
IES-2 BFCC & .654 & --- & --- & .843 \\
MAIA-2 Body Listening & .826 & --- & --- & .860 \\
MAIA-2 Trusting & .872 & --- & --- & .823 \\
\bottomrule
\end{tabular}
\end{table}

\subsection{\textcolor{black}{Exploratory Comparison of LookForward Forecasts with Post-Meal Reports}}
\label{app:lookforward-forecast-check}

\textcolor{black}{We compared LookForward forecasts with post-meal reports for Week~2 meals with exactly one accepted forecast card for the assigned Outcome Focus and complete corresponding ratings. For Body forecasts, we averaged the absolute errors across the five outcomes within each meal. For Decision forecasts, we used the absolute error for decision satisfaction. Mean absolute error was 0.89 points for Body (11 meals from seven participants) and 0.75 points for Decision (12 meals from ten participants) on the 1--7 scale.}

\textcolor{black}{For example, one Decision card cited two earlier meals, suggested a modification, and forecast satisfaction of 6. The participant selected the card and later reported satisfaction of 5. Card selection indicates which suggestion the participant selected in the interface. Card selection indicates which suggestion the participant selected in the interface, but the available records do not establish whether the participant enacted the suggestion exactly as proposed. These comparisons describe agreement between selected forecasts and subsequent self-reports, rather than validating forecast accuracy across all suggestions. Estimating the predictive contribution of personal history would require comparing forecasts from the same model with and without that history while holding the current context fixed.}


\paragraph{Meal Records and AI Requests.}
\textcolor{black}{Meal records were assigned to study weeks using timestamps and participant-specific phase boundaries, retaining eligible records under each participant's assigned condition. For each week, L counts retained meal logs, F counts meals with linked pre-meal context, prediction, post-meal outcome, and reflection records, and K counts meals with at least one decision package marked complete. Records were linked by participant and meal ID. Workflow coverage (F) indicates the presence of all four records, not completeness of individual rating fields. AI requests were counted using distinct request IDs in the raw agent-event logs. Of 261 request attempts, 247 returned support cards and 14 were unavailable. Meals with multiple requests were counted once in the requested-meal column.}

\begin{table*}[p]
\centering\scriptsize\setlength{\tabcolsep}{2.5pt}
\caption{\textcolor{black}{Participant-level meal records by study week and Week~2 AI request attempts. L, F, and K denote retained meal logs, meals with all four linked workflow records, and meals with a completed decision package, respectively.}}
\label{tab:participant-meal-coverage}
{\color{black}\begin{tabular}{llrrrrrrrrrrrrrr}
\toprule
Participant & Focus & L1 & F1 & K1 & L2 & F2 & K2 & L3 & F3 & K3 & L total & F total & K total & AI requests & Distinct Meals with AI requests \\
\midrule
P32378 & Body & 10 & 10 & 10 & 9 & 8 & 8 & 13 & 11 & 11 & 32 & 29 & 29 & 5 & 5 \\
P33074 & Body & 17 & 16 & 16 & 16 & 16 & 16 & 8 & 6 & 6 & 41 & 38 & 38 & 8 & 8 \\
P34265 & Body & 10 & 8 & 8 & 9 & 8 & 8 & 7 & 6 & 6 & 26 & 22 & 22 & 8 & 8 \\
P35832 & Body & 13 & 13 & 13 & 10 & 10 & 10 & 10 & 10 & 10 & 33 & 33 & 33 & 11 & 9 \\
P36382 & Body & 20 & 20 & 18 & 17 & 17 & 17 & 17 & 17 & 17 & 54 & 54 & 52 & 12 & 11 \\
P41332 & Body & 14 & 14 & 14 & 9 & 9 & 9 & 11 & 11 & 11 & 34 & 34 & 34 & 12 & 9 \\
P45473 & Body & 9 & 8 & 8 & 6 & 6 & 6 & 7 & 6 & 6 & 22 & 20 & 20 & 9 & 6 \\
P53197 & Body & 18 & 18 & 18 & 20 & 20 & 20 & 22 & 22 & 22 & 60 & 60 & 60 & 6 & 6 \\
P56347 & Body & 9 & 9 & 9 & 12 & 12 & 12 & 6 & 6 & 6 & 27 & 27 & 27 & 8 & 8 \\
P65173 & Body & 7 & 7 & 6 & 9 & 9 & 8 & 5 & 5 & 4 & 21 & 21 & 18 & 8 & 7 \\
P70417 & Body & 10 & 10 & 10 & 12 & 12 & 12 & 9 & 8 & 8 & 31 & 30 & 30 & 9 & 8 \\
P76408 & Body & 17 & 17 & 17 & 16 & 15 & 15 & 4 & 3 & 3 & 37 & 35 & 35 & 6 & 5 \\
P82247 & Body & 5 & 5 & 5 & 8 & 8 & 8 & 5 & 5 & 5 & 18 & 18 & 18 & 6 & 6 \\
P91332 & Body & 12 & 12 & 12 & 22 & 22 & 22 & 4 & 4 & 4 & 38 & 38 & 38 & 7 & 6 \\
P93199 & Body & 15 & 15 & 14 & 14 & 14 & 14 & 9 & 8 & 8 & 38 & 37 & 36 & 9 & 9 \\
P98369 & Body & 15 & 15 & 15 & 8 & 8 & 7 & 7 & 7 & 7 & 30 & 30 & 29 & 11 & 8 \\
P18166 & Decision & 4 & 4 & 4 & 4 & 4 & 4 & 8 & 8 & 8 & 16 & 16 & 16 & 3 & 3 \\
P24624 & Decision & 14 & 14 & 14 & 12 & 7 & 7 & 14 & 6 & 6 & 40 & 27 & 27 & 6 & 5 \\
P26570 & Decision & 10 & 10 & 10 & 8 & 8 & 8 & 8 & 8 & 8 & 26 & 26 & 26 & 6 & 5 \\
P32250 & Decision & 4 & 4 & 4 & 5 & 5 & 5 & 3 & 3 & 3 & 12 & 12 & 12 & 5 & 5 \\
P33849 & Decision & 12 & 12 & 12 & 9 & 9 & 9 & 10 & 10 & 10 & 31 & 31 & 31 & 8 & 8 \\
P40578 & Decision & 9 & 9 & 0 & 6 & 6 & 5 & 6 & 6 & 6 & 21 & 21 & 11 & 7 & 5 \\
P44359 & Decision & 19 & 18 & 18 & 18 & 18 & 18 & 13 & 13 & 13 & 50 & 49 & 49 & 7 & 7 \\
P45604 & Decision & 7 & 7 & 7 & 6 & 6 & 6 & 6 & 6 & 6 & 19 & 19 & 19 & 6 & 6 \\
P54243 & Decision & 11 & 8 & 8 & 6 & 6 & 6 & 6 & 4 & 4 & 23 & 18 & 18 & 7 & 6 \\
P68727 & Decision & 15 & 13 & 12 & 10 & 8 & 8 & 10 & 6 & 6 & 35 & 27 & 26 & 6 & 6 \\
P73558 & Decision & 7 & 7 & 7 & 7 & 7 & 7 & 5 & 5 & 5 & 19 & 19 & 19 & 7 & 6 \\
P73925 & Decision & 5 & 5 & 5 & 4 & 4 & 4 & 6 & 6 & 6 & 15 & 15 & 15 & 5 & 4 \\
P75784 & Decision & 3 & 3 & 3 & 7 & 6 & 6 & 2 & 2 & 2 & 12 & 11 & 11 & 4 & 3 \\
P78391 & Decision & 8 & 8 & 8 & 10 & 10 & 10 & 6 & 6 & 6 & 24 & 24 & 24 & 18 & 10 \\
P84937 & Decision & 16 & 16 & 16 & 19 & 19 & 19 & 12 & 12 & 12 & 47 & 47 & 47 & 7 & 7 \\
P89132 & Decision & 5 & 5 & 5 & 10 & 10 & 10 & 5 & 5 & 5 & 20 & 20 & 20 & 6 & 5 \\
P94757 & Decision & 6 & 4 & 4 & 12 & 12 & 12 & 0 & 0 & 0 & 18 & 16 & 16 & 4 & 4 \\
P98754 & Decision & 20 & 20 & 20 & 21 & 21 & 21 & 0 & 0 & 0 & 41 & 41 & 41 & 14 & 12 \\
\midrule
Total &  & 376 & 364 & 350 & 371 & 360 & 357 & 264 & 241 & 240 & 1011 & 965 & 947 & 261 & 226 \\
\bottomrule\end{tabular}}
\end{table*}

\paragraph{Recorded Prediction and Choice Updates After AI Support.}
\textcolor{black}{For Week~2 meals with a time-stamped card display, we examined prediction-update events recorded at or after the first display. Edit-only meals contained a change in at least one assigned numerical prediction without a recorded option switch. Switches required distinct prior and new option text. A switch with prediction required complete, in-range predictions for the assigned Outcome Focus, identified either in the switch event or in a corresponding post-display option-prediction record labeled \texttt{companion switch} for the same participant and meal. All 18 switched meals met this criterion. Meals containing both numerical edits and switches were counted under switches only. Each action column counts distinct meals. These observations establish temporal ordering but do not establish whether AI support caused the recorded changes.}

\begin{table*}[p]
\centering\scriptsize\setlength{\tabcolsep}{2.5pt}
\caption{\textcolor{black}{Week~2 AI request attempts and recorded actions following the first card display. Switch + prediction counts switched meals with documented predictions for the new option, even when numerical ratings remained unchanged. All action counts are meal-level.}}
\label{tab:participant-post-ai-actions}
{\color{black}\begin{tabular}{llrrrrrr}
\toprule
Participant & Outcome Focus & Request attempts & Meals with requests & Card shown & Edit only & Switch & Switch + prediction \\
\midrule
P32378 & Body & 5 & 5 & 5 & 0 & 0 & 0 \\
P33074 & Body & 8 & 8 & 8 & 0 & 0 & 0 \\
P34265 & Body & 8 & 8 & 8 & 0 & 0 & 0 \\
P35832 & Body & 11 & 9 & 9 & 0 & 1 & 1 \\
P36382 & Body & 12 & 11 & 11 & 0 & 1 & 1 \\
P41332 & Body & 12 & 9 & 9 & 3 & 3 & 3 \\
P45473 & Body & 9 & 6 & 5 & 0 & 0 & 0 \\
P53197 & Body & 6 & 6 & 6 & 0 & 0 & 0 \\
P56347 & Body & 8 & 8 & 8 & 0 & 0 & 0 \\
P65173 & Body & 8 & 7 & 7 & 0 & 0 & 0 \\
P70417 & Body & 9 & 8 & 8 & 2 & 2 & 2 \\
P76408 & Body & 6 & 5 & 5 & 0 & 0 & 0 \\
P82247 & Body & 6 & 6 & 6 & 2 & 1 & 1 \\
P91332 & Body & 7 & 6 & 6 & 0 & 3 & 3 \\
P93199 & Body & 9 & 9 & 9 & 0 & 2 & 2 \\
P98369 & Body & 11 & 8 & 8 & 0 & 0 & 0 \\
P18166 & Decision & 3 & 3 & 3 & 0 & 0 & 0 \\
P24624 & Decision & 6 & 5 & 5 & 0 & 0 & 0 \\
P26570 & Decision & 6 & 5 & 5 & 0 & 0 & 0 \\
P32250 & Decision & 5 & 5 & 5 & 0 & 0 & 0 \\
P33849 & Decision & 8 & 8 & 8 & 1 & 1 & 1 \\
P40578 & Decision & 7 & 5 & 5 & 0 & 0 & 0 \\
P44359 & Decision & 7 & 7 & 7 & 0 & 0 & 0 \\
P45604 & Decision & 6 & 6 & 6 & 0 & 1 & 1 \\
P54243 & Decision & 7 & 6 & 2 & 0 & 0 & 0 \\
P68727 & Decision & 6 & 6 & 6 & 0 & 0 & 0 \\
P73558 & Decision & 7 & 6 & 6 & 2 & 0 & 0 \\
P73925 & Decision & 5 & 4 & 4 & 0 & 0 & 0 \\
P75784 & Decision & 4 & 3 & 3 & 0 & 0 & 0 \\
P78391 & Decision & 18 & 10 & 10 & 0 & 2 & 2 \\
P84937 & Decision & 7 & 7 & 7 & 0 & 1 & 1 \\
P89132 & Decision & 6 & 5 & 5 & 0 & 0 & 0 \\
P94757 & Decision & 4 & 4 & 4 & 0 & 0 & 0 \\
P98754 & Decision & 14 & 12 & 12 & 0 & 0 & 0 \\
\midrule
Total &  & 261 & 226 & 221 & 10 & 18 & 18 \\
\bottomrule\end{tabular}}
\end{table*}

\end{document}